\documentclass[10pt]{article}

\usepackage[letterpaper,margin=1in]{geometry}
\usepackage[utf8]{inputenc}
\usepackage[T1]{fontenc}
\usepackage{amsmath,amssymb,amsthm}
\usepackage{bm}
\usepackage{graphicx}
\usepackage{booktabs}
\usepackage{array}
\usepackage{algorithm}
\usepackage{algpseudocode}
\usepackage[square]{natbib}
\usepackage{xcolor}

\usepackage[colorlinks=true,citecolor=blue,linkcolor=blue,urlcolor=blue]{hyperref}
\usepackage{xurl}

\newtheorem{theorem}{Theorem}[section]
\newtheorem{proposition}[theorem]{Proposition}
\newtheorem{lemma}[theorem]{Lemma}
\newtheorem{corollary}[theorem]{Corollary}
\theoremstyle{remark}
\newtheorem{remark}[theorem]{Remark}
\theoremstyle{plain}
\newcounter{hyp}
\renewcommand{\thehyp}{H\arabic{hyp}}
\newenvironment{hyp}{\par\smallskip\refstepcounter{hyp}\noindent(\thehyp):\ }{\par\smallskip}
\newcommand{\hypref}[1]{(\ref{#1})}

\newcommand{\R}{\mathbb{R}}
\newcommand{\Prob}{\mathbb{P}}
\newcommand{\E}{\mathbb{E}}
\newcommand{\ind}{\mathbf{1}}
\newcommand{\KL}{\mathrm{KL}}
\newcommand{\TC}{\mathrm{TC}}
\newcommand{\ESS}{\mathrm{ESS}}
\newcommand{\VRF}{\mathrm{VRF}}
\newcommand{\cvhat}{\widehat{\mathrm{cv}}}

\newcommand{\blfootnote}[1]{%
  \begingroup\renewcommand{\thefootnote}{}\footnotetext{#1}%
  \addtocounter{footnote}{-1}\endgroup}

\begin{document}

\begin{center}
  {\LARGE Defensive nonparametric importance sampling for rare event estimation
    in high dimension\par}

  \vspace{1.4em}
  {\large Jason Beh\textsuperscript{1}, J\'er\^ome Morio\textsuperscript{*2}\par}

  \vspace{1.1em}
  {\footnotesize \textsuperscript{1}Computing \& Mathematical Sciences Division,
    Mohamed bin Zayed University of Artificial Intelligence, Abu Dhabi, UAE\par}
  {\footnotesize \textsuperscript{2}ONERA/DTIS, Universit\'e de Toulouse,
    F-31055 Toulouse, France\par}

  \vspace{1.1em}
  {\small Preprint - \today\par}
\end{center}

\blfootnote{\textsuperscript{*}Corresponding author}
\blfootnote{Emails: Jason.KaiXun@mbzuai.ac.ae, jerome.morio@onera.fr}

\bigskip

Importance sampling estimates a rare event probability efficiently when its auxiliary density is close to the zero-variance density, the original density conditioned on the event. In high dimension, such a density is usually parametric, since nonparametric estimators suffer from the curse of dimensionality. For random vectors with independent coordinates, we propose a nonparametric family of auxiliary densities, within the improved cross-entropy scheme, that remains efficient in dimension several hundred. The auxiliary density is written in Sklar form, with kernel marginals with generalized Pareto tails and a tree of nonparametric pair copulas. It is defensive at two levels: each marginal is mixed with the original one, and the copula with the independence copula. The $d + 1$ mixture weights and the copula smoothing are estimated by held-out cross-entropy, so that no tuning parameter is left to the user; the marginal weights also identify the coordinates that drive the event. For a given density of the family, we show that the coordinates on which the event does not depend only add one-dimensional terms to the divergences that govern the accuracy. We illustrate the method on five test cases in dimension $2$ to $251$, and compare it with subset simulation and with parametric cross-entropy.

\bigskip

\section{Introduction}\label{sec:intro}

Let $\mathbf{X}$ be a random vector of $\R^d$ with density $f$, and let $A \subset \R^d$ be a measurable set such that the probability
\begin{equation}\label{eq:p}
p = \Prob(\mathbf{X} \in A) = \int_{\R^d} \ind_A(\mathbf{x}) \, f(\mathbf{x}) \, \mathrm{d}\mathbf{x}
\end{equation}
is small, say between $10^{-3}$ and $10^{-8}$. We consider the common situation where membership in $A$ can only be checked pointwise, through a function $G : \R^d \to \R$ such that $A = \{\mathbf{x} : G(\mathbf{x}) \le 0\}$, and where each evaluation of $G$ is costly, for instance because it requires the numerical solution of a differential equation. Such rare event probabilities arise in many fields, such as reliability, finance or telecommunications \citep{bucklew2004introduction,rubino2009rare}. With $n$ independent draws of $\mathbf{X}$, crude Monte Carlo has the relative standard deviation $\sqrt{(1-p)/(np)}$, so that about $100/p$ evaluations of $G$ are needed for a relative standard deviation of $10\%$. Two families of methods reduce this cost: splitting methods, such as subset simulation and adaptive multilevel splitting, which write $p$ as a product of larger conditional probabilities \citep{au2001subset,cerou2007adaptive,cerou2012sequential}, and importance sampling (IS), on which we focus.

IS draws from an auxiliary density $q$ and reweights the draws by $f/q$. The zero-variance auxiliary density is $q^\star = \ind_A f / p$, the density of $\mathbf{X}$ conditioned on $A$, which depends on the unknown $p$. Adaptive IS methods \citep{bugallo2017adaptive} therefore learn $q$ iteratively from weighted samples, often within a parametric family, for instance of mixtures \citep{cappe2008adaptive}. For rare events, the cross-entropy (CE) method \citep{rubinstein2004cross} fits $q$ by minimising the Kullback--Leibler divergence to a sequence of intermediate targets that approach $q^\star$, and the improved CE method (iCE) of \citet{papaioannou2019improved} replaces the indicator function of $A$ by a smooth approximation whose sharpness is tuned along the iterations. Gaussian and von Mises--Fisher--Nakagami mixtures are the usual families \citep{wang2016cross,papaioannou2019improved}. Their light tails can slow down convergence when $p$ is very small, and \citet{gao2025safe} combine a light-tailed and a heavy-tailed component in iCE, with a penalised expectation--maximisation algorithm that prunes redundant mixture components, while \citet{zhang2025icengm} let the number of components of a Gaussian mixture adapt to the data along the iterations.

In high dimension, IS suffers from weight degeneracy: unless the sample size grows exponentially with a divergence between $q^\star$ and $q$, a few draws carry almost all the weight \citep{bengtsson2008curse,agapiou2017importance,chatterjee2018}, a phenomenon also observed for rare events \citep{au2003important}. For Gaussian auxiliary densities, the estimation of the covariance matrix alone requires a sample size that grows superlinearly with $d$ \citep{beh2025insight,beh2025phase}. Dedicated parametric strategies have been proposed, based on dimension reduction \citep{uribe2021cross}, on a projection that restricts the adaptation of a Gaussian auxiliary density to a one-dimensional subspace without gradient information \citep{elmasri2021improvement}, or on auxiliary densities built on the stochastic structure of elliptical distributions, combined with gradient information \citep{chiron2023failure}. All these approaches rest on a parametric form chosen before seeing the problem. When $q^\star$ has heavy tails, several modes, or a dependence structure that the family cannot represent, the auxiliary density is misspecified, and the estimator can be inaccurate or very variable. A complementary line of work acts on the importance weights themselves rather than on the auxiliary density: Pareto smoothed importance sampling replaces the largest importance ratios by the quantiles of a generalized Pareto distribution fitted to their upper tail, which stabilises the estimator and, through the estimated shape parameter, diagnoses its reliability \citep{vehtari2024pareto}. We act on the auxiliary density instead.

Nonparametric IS removes this constraint by estimating $q^\star$ with a weighted kernel density estimator \citep{zhang1996nonparametric,neddermeyer2009computationally}. \citet{delyon2021safe} mix such a kernel estimate with a heavy-tailed safe density and show, when the share of the safe density vanishes slowly enough, uniform convergence rates for the sequence of auxiliary densities and a central limit theorem for the resulting estimator. For rare events, the nonparametric adaptive importance sampling (NAIS) algorithm \citep{morio2011non} applies kernel estimation along a sequence of intermediate events. Kernel density estimation is, however, subject to the curse of dimensionality, so that these methods are in practice limited to a moderate dimension. \citet{demangechryst2024variational} extended nonparametric adaptive IS to high dimension with a variational autoencoder trained on weighted samples, and \citet{dasgupta2024rein} built the auxiliary density with normalizing flows. These approaches handle many coordinates, at the price of a neural network, its architecture and its training at each iteration.

In this paper, we propose a different route to nonparametric IS in high dimension, for random vectors with independent coordinates, $f = \prod_{j=1}^d f_j$. This setting covers most rare event problems, which can be written in terms of a standard Gaussian vector through a known transformation. The auxiliary density is written in Sklar form, with $d$ univariate marginals and a copula. The marginals are estimated one at a time, so that they do not suffer from the curse of dimensionality. Since the marginals of $q^\star$ are often heavier-tailed than those of $f$, each marginal combines a weighted kernel density estimator in its body with generalized Pareto tails, following the extreme value mixture models of \citet{macdonald2011flexible}. The dependence is modelled by the simplest vine copula \citep{bedford2002vines,aas2009pair}, a tree of bivariate copulas whose structure is selected from the data \citep{dissmann2013selecting}. Each bivariate copula is estimated by the nonparametric transformation local likelihood estimator of \citet{geenens2017probit}, whose use within vines evades the curse of dimensionality \citep{nagler2016evading}, and the smoothing of these estimators is estimated from the weighted sample at each iteration. Since the coordinates of $\mathbf{X}$ are independent, this copula does not describe the dependence of $f$, but the dependence that the event induces in $q^\star$.

A learned auxiliary density can be lighter-tailed than $f$ in some directions, or miss part of $A$, which may make the variance of the IS estimator very large or infinite. The classical remedy is the defensive mixture, which keeps a fixed proportion of $f$ in the auxiliary density \citep{hesterberg1995weighted,owen2000safe}. We adapt this idea to the Sklar form, and let the data decide how much defence is needed: each marginal is a mixture of the corresponding marginal of $f$ and of its learned estimate, and the copula is a mixture of the learned copula and of the independence copula. These $d+1$ mixture weights, together with the smoothing of the copula, are estimated at each iteration by maximising a held-out weighted log-likelihood, that is, an out-of-sample version of the cross-entropy criterion. A coordinate on which the event does not depend thus keeps a marginal close to that of $f$, and adds little noise to the importance weights, while the learned dependence is used only to the extent that the weighted sample supports it. In high dimension, where the event often depends weakly on most coordinates, this is what prevents the degeneracy of the importance weights, as we show in Section~\ref{sec:theory} under conditions on the learned marginals and on the copula. As a by-product, the estimated marginal weights indicate which coordinates drive the event.

The contributions of the paper are the following.
\begin{itemize}
\item A nonparametric family of auxiliary densities in Sklar form, made of generalized Pareto--kernel--generalized Pareto marginals and a tree of nonparametric pair copulas, which is fitted to weighted samples and remains usable in dimension several hundred.
\item A defensive mechanism at the level of each marginal and of the copula, whose $d+1$ weights are estimated by held-out cross-entropy rather than set by the user, and which indicates, at no extra cost, the coordinates that drive the event.
\item An analysis of this family in high dimension, which bears on a given density of the family and not on the learning step. Its divergences from $q^\star$ split into a marginal and a dependence part. The coordinates on which the event does not depend, and which the copula does not couple to the others, only contribute one-dimensional terms, so that the relative variance of the estimator based on $n$ draws remains of order $1/n$ whatever their number, provided the sum of these one-dimensional divergences stays bounded, which holds when their weights are equal to $1$, and more generally when their learned marginals are close enough to those of $f$. For a half-space event driven by many coordinates, the marginals of $q^\star$ carry most of its divergence from $f$.
\item An adaptive algorithm that embeds this family in the iCE scheme, recycles the draws of the previous iteration, and whose few remaining constants are set once and kept unchanged in all the experiments. In five examples in dimension $2$ to $251$, it remains accurate where iCE with parametric mixtures fails. Its main benefit is robustness rather than efficiency in a given example: it is not the most accurate method in every example, but it works in all of them without the choice of a parametric family.
\end{itemize}

The paper is organised as follows. Section~\ref{sec:background} sets the problem and recalls the necessary background on IS, the iCE scheme and copulas. Section~\ref{sec:method} presents the proposed method: the auxiliary family, its estimation and the complete algorithm. Section~\ref{sec:theory} studies the family in high dimension, with proofs in Appendix~\ref{app:proofs}. Section~\ref{sec:experiments} presents five numerical examples of increasing dimension, in which the method is compared with subset simulation and with iCE based on parametric mixtures. Section~\ref{sec:discussion} discusses the limitations of the approach and concludes.

\section{Setting and background}\label{sec:background}

\subsection{Setting}\label{sec:setting}

Throughout the paper, $\varphi$ and $\Phi$ denote the density and the cumulative distribution function of the standard normal distribution, $\mathbf{I}_d$ the identity matrix of size $d$, and $\ind_B$ the indicator function of a set $B$. The random vector $\mathbf{X} = (X_1, \dots, X_d)$ has independent coordinates, with density
\begin{equation}\label{eq:f}
f(\mathbf{x}) = \prod_{j=1}^d f_j(x_j),
\end{equation}
where $f_j$ is the density of $X_j$, with cumulative distribution function $F_j$. The rare event is $A = \{\mathbf{x} \in \R^d : G(\mathbf{x}) \le 0\}$ for a measurable function $G$, and $p$ is given by~\eqref{eq:p}. The cost of an estimator of $p$ is its number of evaluations of $G$.

The independence~\eqref{eq:f} is not restrictive in practice. Most rare event problems are defined in terms of a random vector $\mathbf{Z} = T(\mathbf{X})$, where $\mathbf{X} \sim \mathcal{N}(\mathbf{0}, \mathbf{I}_d)$ and $T$ is a known map: for instance the Rosenblatt transformation \citep{rosenblatt1952remarks,hohenbichler1981nonnormal}, the Nataf transformation \citep{lebrun2009innovating}, or a stochastic representation of $\mathbf{Z}$, possibly of a dimension different from $d$. The event $\{\mathbf{Z} \in B\}$ is then the event $\{\mathbf{X} \in T^{-1}(B)\}$, with independent coordinates and $f_j = \varphi$, and all the examples of Section~\ref{sec:experiments} are of this form. The method is nevertheless written for general marginals $f_j$, which it only uses through their densities, cumulative distribution functions and quantile functions. It relies, however, on two assumptions. First, the coordinates must be independent, as in~\eqref{eq:f}: the defensive mechanism of Section~\ref{sec:family} mixes the auxiliary density with $f$ coordinate by coordinate, which only protects the importance weights when $f$ is a product density. Second, the tails of each $f_j$ must be lighter than any exponential, in the sense that $\log f_j(x)/|x| \to -\infty$ as $|x| \to \infty$, as Gaussian tails are. The weight of $f_j$ in the $j$-th auxiliary marginal may indeed vanish, and the learned marginal that then remains is only guaranteed to have tails at least as heavy as an exponential, with an estimated scale (Section~\ref{sec:marginals}). Under this condition, the ratio of $f_j$ to this marginal is bounded in the tails whatever the scale, whereas exponential tails of $f_j$ would require a lower bound on the scale, and heavier tails could make the importance weights unbounded.

\subsection{Importance sampling, divergences and defensive mixtures}\label{sec:is}

Given an auxiliary density $q$ such that $q(\mathbf{x}) > 0$ whenever $\ind_A(\mathbf{x}) f(\mathbf{x}) > 0$, the IS estimator of $p$ based on $n$ independent draws $\mathbf{X}_1, \dots, \mathbf{X}_n$ from $q$ is
\begin{equation}\label{eq:is}
\widehat{p} = \frac{1}{n} \sum_{i=1}^n \ind_A(\mathbf{X}_i) \, \frac{f(\mathbf{X}_i)}{q(\mathbf{X}_i)} .
\end{equation}
It is unbiased, and its accuracy depends on the discrepancy between $q$ and $q^\star = \ind_A f / p$, which we measure by the Kullback--Leibler divergence and the $\chi^2$-divergence, defined for probability densities $h$ and $g$ by
\[
\KL(h \,\|\, g) = \int h \log \frac{h}{g}, \qquad \chi^2(h \,\|\, g) = \int \frac{h^2}{g} - 1 .
\]
Both are nonnegative, and both vanish if and only if $g = h$. The $\chi^2$-divergence gives the relative variance of~\eqref{eq:is},
\begin{equation}\label{eq:relvar}
\E\left[\left(\frac{\widehat{p}}{p} - 1\right)^2\right] = \frac{\chi^2(q^\star \,\|\, q)}{n},
\end{equation}
so that the sample size needed for a given coefficient of variation is proportional to $\chi^2(q^\star \,\|\, q)$. The Kullback--Leibler divergence gives the order of magnitude of the sample size needed for IS to be accurate at all: about $\exp \KL(q^\star \,\|\, q)$ draws are necessary, and they are sufficient when the logarithm of the likelihood ratio $q^\star/q$ is concentrated in some sense \citep{chatterjee2018,agapiou2017importance}.

To study IS in high dimension, we consider, as \citet{beh2025insight} and \citet{beh2026consistency}, a sequence of problems indexed by the dimension $d$, in which $G$, $p$, $q$ and the sample size $n$ may depend on $d$, and we say that $\widehat{p}$ is consistent if $\widehat{p}/p \to 1$ in probability as $d \to \infty$. The following lemma collects results of these two works, which relate consistency, variance and weight degeneracy to the divergences.

\begin{lemma}\label{lem:criteria}
Let $\mathbf{X}$ be drawn from $q$, and let $Z = q^\star(\mathbf{X})/q(\mathbf{X}) - 1$.
\begin{enumerate}
\item[(i)] For any $n \to \infty$, the estimator $\widehat{p}$ is consistent if and only if $(q^\star/q)(\mathbf{Y})/n \to 0$ in probability, where $\mathbf{Y}$ is drawn from $q^\star$ \citep[Theorem~1]{beh2026consistency}. In particular, if $\sup_d \KL(q^\star \,\|\, q) < \infty$, then $\widehat{p}$ is consistent for any $n \to \infty$ \citep[Lemma~3]{beh2026consistency}.
\item[(ii)] For any $n \ge 1$, the relative variance of $\widehat{p}$ is given by~\eqref{eq:relvar}.
\item[(iii)] If $\sup_d \E|Z|^{2+\beta} < \infty$ for some $\beta > 0$ and $\inf_d \chi^2(q^\star \,\|\, q) > 0$, then for any $n \to \infty$ we have, in distribution,
  \[
    \sqrt{\frac{n}{\chi^2(q^\star \,\|\, q)}} \left( \frac{\widehat{p}}{p} - 1 \right) \longrightarrow \mathcal{N}(0,1).
  \]
\item[(iv)] If $\sup_d \chi^2(f \,\|\, q) < \infty$, then for any $n \to \infty$, the largest of the importance weights $w_i = f(\mathbf{X}_i)/q(\mathbf{X}_i)$ carries a vanishing share of their sum \citep[Remark~3.3]{beh2025insight}:
  \[
    \E\left[ \frac{\max_{i \le n} w_i}{\sum_{i \le n} w_i} \right] \longrightarrow 0 .
  \]
\end{enumerate}
\end{lemma}

The first part of item~(i) is a necessary and sufficient condition; the second part is a simple sufficient condition, far from sharp \citep{beh2026consistency}, which is the one used in Section~\ref{sec:theory}. Item~(iii) justifies the confidence intervals $\widehat{p}\,(1 \pm 1.96\, \cvhat)$ used in Section~\ref{sec:experiments}, when the estimated coefficient of variation is consistent. The condition $n \gg \chi^2(q^\star \,\|\, q)$ alone is not enough: a rare and large weight can carry most of the variance while being absent from the sample. Item~(iv) states that the importance weights do not degenerate when $\sup_d \chi^2(f \,\|\, q) < \infty$.

The variance of~\eqref{eq:is} is infinite as soon as $\int_A f^2/q = \infty$, which happens when $q$ has lighter tails than $f$ on $A$. A defensive mixture $q_\lambda = \lambda f + (1 - \lambda) g$, where $g$ is any density and $\lambda \in (0,1]$, prevents this \citep{hesterberg1995weighted}: since $f/q_\lambda \le 1/\lambda$,
\begin{equation}\label{eq:defensive}
\chi^2(q^\star \,\|\, q_\lambda) \le \frac{1}{\lambda p} - 1,
\end{equation}
so that, for small $p$, the variance is at most about $1/\lambda$ times that of crude Monte Carlo with the same number of draws, whatever $g$. \citet{owen2000safe} showed how to combine such mixtures with control variates. The price of this safety is that a fraction $\lambda$ of the draws follows $f$ and rarely falls in $A$, which is why $\lambda$ is kept small in practice.

\subsection{Cross-entropy and improved cross-entropy}\label{sec:ice}

Adaptive IS methods for rare events build a sequence of auxiliary densities $q_0 = f, q_1, q_2, \dots$ that approach a sequence of intermediate targets $\pi_1, \pi_2, \dots$ ending close to $q^\star$. In the CE method \citep{rubinstein2004cross}, $q_k$ is the member of a family $\mathcal{Q}$ that minimises the Kullback--Leibler divergence from $\pi_k$, estimated with weighted draws from $q_{k-1}$:
\begin{equation}\label{eq:ce}
q_k = \operatorname*{arg\,max}_{q \in \mathcal{Q}} \sum_{i=1}^N w_i \log q(\mathbf{X}_i),
\qquad
w_i = \frac{\pi_k(\mathbf{X}_i)}{q_{k-1}(\mathbf{X}_i)},
\qquad \mathbf{X}_i \sim q_{k-1}.
\end{equation}
In other words, $q_k$ is a weighted maximum likelihood estimate. The quality of such a weighted sample is measured by the effective sample size $\ESS = (\sum_i w_i)^2 / \sum_i w_i^2$, which is close to $N$ when $q_{k-1}$ is close to $\pi_k$ and collapses when a few weights dominate. In the original CE method, $\pi_k$ is the density of $\mathbf{X}$ conditioned on $\{G \le \gamma_k\}$, with $\gamma_k$ a quantile of the values of $G$ on the current sample, so that only a fraction of the draws carry a nonzero weight. The iCE method of \citet{papaioannou2019improved} uses instead the smooth targets
\begin{equation}\label{eq:smooth}
\pi_k(\mathbf{x}) \propto \Phi\!\left( -\frac{G(\mathbf{x})}{\sigma_k} \right) f(\mathbf{x}),
\end{equation}
which tend to $q^\star$ as $\sigma_k \to 0$, so that every draw contributes to the fit. The smoothing parameter $\sigma_k < \sigma_{k-1}$ is chosen without new evaluations of $G$, so that the coefficient of variation of the ratios $\Phi(-G(\mathbf{X}_i)/\sigma_k) /\allowbreak \Phi(-G(\mathbf{X}_i)/\sigma_{k-1})$ on the draws from $q_{k-1}$ is equal to a target value $\delta$. The algorithm stops when the coefficient of variation of the ratios $\ind_A(\mathbf{X}_i) / \Phi(-G(\mathbf{X}_i)/\sigma_{k-1})$ on the same draws, which approximately follow $\pi_{k-1}$, falls below $\delta$: the current auxiliary density is then close enough to $q^\star$, and $p$ is estimated by~\eqref{eq:is}. When the draws cannot be considered as distributed according to $\pi_{k-1}$, these ratios are weighted by importance weights, as in Section~\ref{sec:algorithm}.

\subsection{Copulas and vine copulas}\label{sec:copulas}

By Sklar's theorem \citep{sklar1959fonctions}, a density $q$ on $\R^d$ with continuous marginals $q_1, \dots, q_d$ and cumulative distribution functions $Q_1, \dots, Q_d$ can be written
\begin{equation}\label{eq:sklar}
q(\mathbf{x}) = c\big( Q_1(x_1), \dots, Q_d(x_d) \big) \prod_{j=1}^d q_j(x_j),
\end{equation}
where the copula density $c$ on $[0,1]^d$ describes the dependence between the coordinates, independently of their marginals. Estimating $q$ thus splits into $d$ univariate problems and one copula estimation problem, carried out on the pseudo-observations $U_{ij} = Q_j(X_{ij}) \in [0,1]$, where $X_{ij}$ is the $j$-th coordinate of the $i$-th draw $\mathbf{X}_i$.

Vine copulas \citep{bedford2002vines,aas2009pair} build $c$ from bivariate copulas organised along a sequence of trees: the first tree couples pairs of variables, and the next trees couple pairs of variables conditionally on others. Truncating the construction after its first tree gives the simplest member of the class, a tree copula
\begin{equation}\label{eq:tree}
c(\mathbf{u}) = \prod_{(j,l) \in \mathcal{T}} c_{jl}(u_j, u_l),
\end{equation}
where $\mathcal{T}$ is a spanning tree of $\{1, \dots, d\}$ with $d - 1$ edges and each $c_{jl}$ is a bivariate copula density. The tree $\mathcal{T}$ is usually selected as the maximum spanning tree for the absolute empirical Kendall's $\tau$ between pairs of variables \citep{dissmann2013selecting}. Each pair copula can be parametric (Gaussian, Student, Clayton, \dots) or nonparametric. The transformation local likelihood (TLL) estimator of \citet{geenens2017probit} maps the pseudo-observations to the normal scale, $\Phi^{-1}(U_{ij})$, estimates the density $k_{jl}$ of the transformed pair $(\Phi^{-1}(U_{ij}), \Phi^{-1}(U_{il}))$ by local likelihood with a Gaussian kernel, and returns
\begin{equation}\label{eq:tll}
\widehat{c}_{jl}(u_j, u_l) = \frac{\widehat{k}_{jl}\big(\Phi^{-1}(u_j), \Phi^{-1}(u_l)\big)}{\varphi\big(\Phi^{-1}(u_j)\big) \, \varphi\big(\Phi^{-1}(u_l)\big)}.
\end{equation}
With a local polynomial of degree zero, $\widehat{k}_{jl}$ is a kernel density estimator on the normal scale, whose bandwidth is set by default by a plug-in rule. Since $\widehat{k}_{jl}$ need not have standard normal margins, \eqref{eq:tll} need not have uniform margins; \texttt{pyvinecopulib} \citep{pyvinecopulib}, which we use in Section~\ref{sec:experiments}, stores it on an interpolation grid and rescales it so that its margins are uniform, up to a numerical error. We assume below that each pair copula has uniform margins, so that~\eqref{eq:tree} is a copula density. Since each pair copula is a bivariate function, the estimation error of such a vine does not deteriorate with the dimension in the way that of a $d$-dimensional kernel estimator does \citep{nagler2016evading}.

\section{Defensive nonparametric importance sampling}\label{sec:method}

This section presents the proposed method, which forms, together with its analysis in Section~\ref{sec:theory}, the main contribution of the paper. The method follows the iCE scheme of Section~\ref{sec:ice}, but it replaces the parametric family $\mathcal{Q}$ by a nonparametric family of auxiliary densities. Existing nonparametric IS methods estimate $q^\star$ with a $d$-dimensional kernel density estimator, possibly mixed with a safe density whose weight is fixed or prescribed in advance (Section~\ref{sec:intro}). The proposed family differs from them in three respects.
\begin{itemize}
\item It is written in Sklar form, with $d$ univariate marginals and a tree of bivariate copulas, so that only one- and two-dimensional densities are estimated, whatever the dimension.
\item It is defensive at two levels: each marginal is mixed with the corresponding marginal of $f$, and the copula with the independence copula, instead of a single global mixture with $f$.
\item The $d + 1$ weights of these mixtures and the smoothing of the copula are not set by the user, but estimated at each iteration by a held-out version of the cross-entropy criterion.
\end{itemize}
These three ingredients make the method usable in dimension several hundred without any tuning, and the estimated marginal weights indicate which coordinates drive the event. Section~\ref{sec:family} defines the auxiliary family, Sections~\ref{sec:marginals} and~\ref{sec:defence} describe how it is fitted to a weighted sample, and Section~\ref{sec:algorithm} gives the complete algorithm.

\subsection{The auxiliary family}\label{sec:family}

The auxiliary densities have the Sklar form~\eqref{eq:sklar}, with defensive components at the level of each marginal and of the copula:
\begin{equation}\label{eq:q}
q(\mathbf{x}) = \Big[ (1 - \kappa) \, c_{\mathcal{T}}\big( \widetilde{Q}_1(x_1), \dots, \widetilde{Q}_d(x_d) \big) + \kappa \Big] \prod_{j=1}^d \widetilde{q}_j(x_j),
\qquad
\widetilde{q}_j = \lambda_j f_j + (1 - \lambda_j) \, \widehat{g}_j .
\end{equation}
Its two components are the following.
\begin{itemize}
\item The $j$-th marginal $\widetilde{q}_j$, with cumulative distribution function $\widetilde{Q}_j$, is a mixture of two densities: the marginal $f_j$ of $f$, with weight $\lambda_j \in [0, 1]$, and a learned marginal $\widehat{g}_j$, with weight $1 - \lambda_j$ (Section~\ref{sec:marginals}).
\item The copula is a mixture of two copulas: the independence copula, whose density is equal to $1$, with weight $\kappa \in [0, 1]$, and a learned tree copula $c_{\mathcal{T}}$ of the form~\eqref{eq:tree}, whose pair copulas are TLL estimators~\eqref{eq:tll}, with weight $1 - \kappa$.
\end{itemize}
The $d + 1$ weights $\lambda_1, \dots, \lambda_d, \kappa$ and the smoothing of the TLL estimators are estimated from the data (Section~\ref{sec:defence}). Sampling from~\eqref{eq:q} is straightforward: a vector $\mathbf{u}$ is drawn from the tree copula and, with probability $\kappa$, replaced by a vector of independent uniform variables, and then $x_j = \widetilde{Q}_j^{-1}(u_j)$ for each $j$. The inverse of $\widetilde{Q}_j$ has no closed form when $0 < \lambda_j < 1$; it is obtained by linear interpolation of $\widetilde{Q}_j$ on the union of the quantiles of $f_j$ and of $\widehat{g}_j$ at $200$ logarithmically spaced probabilities in each tail, between $10^{-13}$ and $10^{-2}$, and $600$ equally spaced probabilities in between. The draws thus follow a close approximation of $\widetilde{q}_j$, whose exact density is used in the importance weights; we did not detect any effect of this approximation. All the computations are carried out on log-densities, which avoids underflow in high dimension.

The two defensive levels play different roles. When $\lambda_j = 1$, the $j$-th coordinate keeps its original marginal $f_j$: the coordinates on which the event does not depend need not be re-estimated, and then add no estimation noise to the importance weights, which is what makes the family usable in high dimension. The weight $\kappa$ protects against an unreliable learned dependence: since the copula density in~\eqref{eq:q} is bounded below by $\kappa$, the learned dependence cannot make $q$ vanish where its marginals do not. Since $f = \prod_j f_j$, the importance weight satisfies
\begin{equation}\label{eq:bound}
\frac{f(\mathbf{x})}{q(\mathbf{x})} \le \frac{1}{\kappa} \prod_{j=1}^d \frac{f_j(x_j)}{\widetilde{q}_j(x_j)} \le \frac{1}{\kappa} \prod_{j=1}^d \frac{1}{\lambda_j},
\end{equation}
where $1/0$ is understood as $+\infty$. Unlike the classical bound~\eqref{eq:defensive}, this bound depends on the number of coordinates whose weight $\lambda_j$ is small, and it is infinite when some $\lambda_j$, or $\kappa$, vanish. The factor $f_j/\widetilde{q}_j$ is then controlled by the learned marginal $\widehat{g}_j$ alone, which is why the tails of $\widehat{g}_j$ are chosen at least as heavy as an exponential in Section~\ref{sec:marginals}; the ratio can nevertheless be large in the body of $\widehat{g}_j$ if it has a deep trough, for instance between two modes. Section~\ref{sec:theory} shows that, for the coordinates on which the event depends weakly, the relevant quantities are the divergences $\chi^2(f_j \,\|\, \widetilde{q}_j)$ rather than the worst case~\eqref{eq:bound}.

\subsection{Learned marginals with generalized Pareto tails}\label{sec:marginals}

Let $(\mathbf{x}_i, w_i)_{i=1}^n$ be a weighted sample with normalised weights, $\sum_i w_i = 1$, and let $j$ be a coordinate. The learned marginal $\widehat{g}_j$ is fitted to the values $x_{1j}, \dots, x_{nj}$ of the $j$-th coordinate, with the weights $w_1, \dots, w_n$. It is a generalized Pareto--kernel--generalized Pareto density, in the spirit of the extreme value mixture models of \citet{macdonald2011flexible}: a kernel density estimator in the body of the distribution, and generalized Pareto tails. Let $t_j^L$ and $t_j^R$ be the weighted quantiles of order $0.1$ and $0.9$ of $x_{1j}, \dots, x_{nj}$, obtained by linear interpolation of the cumulative weights of the sorted values, and let $P_j^L$, $P_j^R$ and $P_j^B = 1 - P_j^L - P_j^R$ be the total weights of the points whose $j$-th coordinate is strictly below $t_j^L$, strictly above $t_j^R$, and in $[t_j^L, t_j^R]$; since the weights are discrete, $P_j^L$ and $P_j^R$ are close to $0.1$, but not equal to it in general. Then
\begin{equation}\label{eq:gkg}
\widehat{g}_j(x) =
\begin{cases}
P_j^L \, \psi_{\xi_j^L, s_j^L}(t_j^L - x) & \text{if } x < t_j^L, \\[2pt]
P_j^B \, \dfrac{\widehat{k}_j(x)}{\int_{t_j^L}^{t_j^R} \widehat{k}_j(y) \, \mathrm{d}y} & \text{if } t_j^L \le x \le t_j^R, \\[8pt]
P_j^R \, \psi_{\xi_j^R, s_j^R}(x - t_j^R) & \text{if } x > t_j^R,
\end{cases}
\end{equation}
where $\psi_{\xi, s}(y) = s^{-1} (1 + \xi y / s)^{-1 - 1/\xi}$, $y \ge 0$, is the generalized Pareto density with shape $\xi$ and scale $s$, with $\psi_{0, s}(y) = s^{-1} e^{-y/s}$.

\paragraph{Body.} The function $\widehat{k}_j$ is the weighted Gaussian kernel density estimator of the values $x_{ij}$ that lie in $[t_j^L, t_j^R]$. Its bandwidth is given by Silverman's rule $1.06 \, \widehat{s}_j \, \ESS_j^{-1/5}$, where $\widehat{s}_j$ is the weighted standard deviation of these values and the sample size is replaced by their effective sample size $\ESS_j = (\sum_{i \in B_j} w_i)^2 / \sum_{i \in B_j} w_i^2$, where $B_j$ is the set of the indices of these values. The normalising integral in~\eqref{eq:gkg} is computed with $\Phi$.

\paragraph{Tails.} The parameters $(\xi_j^L, s_j^L)$ and $(\xi_j^R, s_j^R)$ are estimated by weighted maximum likelihood on the exceedances $t_j^L - x_{ij}$ and $x_{ij} - t_j^R$, under the constraint $\xi \in [0, 1]$. The lower bound $\xi \ge 0$ gives tails at least as heavy as an exponential and an unbounded support, so that $q > 0$ everywhere and the IS estimator is unbiased. When the exceedances of a tail have an effective sample size below $5$, this tail is exponential ($\xi = 0$), with the weighted mean excess as scale.

The thresholds $t_j^L$ and $t_j^R$ are fixed quantiles rather than estimated ones: their only role is to separate a body, where the sample is dense enough for a kernel estimator, from tails, where it is not.

\subsection{Defensive weights and copula smoothing by held-out cross-entropy}\label{sec:defence}

It remains to choose the weights $\lambda_1, \dots, \lambda_d$ and $\kappa$, and the smoothing of the tree copula. Choosing them by weighted maximum likelihood on the sample used to fit $\widehat{g}_j$ and $c_{\mathcal{T}}$ would always favour these learned components, which fit their own sample best, and would never select any defence. We therefore use a held-out version of the cross-entropy criterion~\eqref{eq:ce}: the weighted sample is split at random into two halves, with index sets $I_1$ and $I_2$; the learned components are fitted on one half, with weights renormalised within this half, and evaluated on the other half, and the roles of the two halves are then exchanged. The same split is used for all the coordinates and for the copula. Since the weights are renormalised within a half, a tail of a learned marginal may contain few points there and be poorly estimated; this only affects the held-out values, and through them the weights below, since the learned components used in~\eqref{eq:q} are refitted on the whole sample. The marginal weights are estimated first, one coordinate at a time, and the copula smoothing and weight afterwards, so that each step is a one-dimensional optimisation; no evaluation of $G$ is needed.

\paragraph{Marginal weight $\lambda_j$.} Let $j$ be a coordinate. For $a \in \{1, 2\}$, let $\widehat{g}_j^{(a)}$ be the learned marginal of the $j$-th coordinate fitted on the half $I_a$ as in Section~\ref{sec:marginals}, and, for each point $i$ of the other half, let $\widehat{g}_{ij} = \widehat{g}_j^{(a)}(x_{ij})$ be its held-out value at the $j$-th coordinate of this point. The weight $\lambda_j$ maximises the held-out log-likelihood of the $j$-th marginal,
\begin{equation}\label{eq:lambda}
\ell_j(\lambda) = \sum_{i=1}^n w_i \log\big( \lambda f_j(x_{ij}) + (1 - \lambda) \, \widehat{g}_{ij} \big),
\end{equation}
a concave function of $\lambda$, which is maximised by the expectation--maximisation (EM) iterations
\[
\lambda \leftarrow \sum_{i=1}^n w_i \, \frac{\lambda f_j(x_{ij})}{\lambda f_j(x_{ij}) + (1 - \lambda) \, \widehat{g}_{ij}},
\]
started from $\lambda = 1/2$ and stopped when $\lambda$ changes by less than $10^{-9}$, or after $500$ iterations. The learned marginal $\widehat{g}_j$ used in~\eqref{eq:q} is then refitted on the whole sample. A small $\lambda_j$ means that the learned marginal predicts the $j$-th coordinate of unseen points better than $f_j$ does, that is, that the target departs from $f$ along this coordinate; a value of $\lambda_j$ close to $1$ means that it does not.

\paragraph{Copula smoothing and copula weight $\kappa$.} Once the marginals are fitted, the points are mapped to the pseudo-observations $u_{ij} = \widetilde{Q}_j(x_{ij})$, clipped to $[10^{-10}, 1 - 10^{-10}]$. They are computed with the marginals refitted on the whole sample, so that the held-out evaluation of the copula is not entirely out of sample; this may make the held-out scores below slightly optimistic, and the selected smoothing and copula weight slightly too small. The smoothing of the tree copula is controlled by a single bandwidth multiplier $m > 0$, which multiplies the default bandwidth of the TLL estimators of all the pair copulas. For a given $m$ and $a \in \{1, 2\}$, let $\widehat{c}^{(a)}_m$ be the tree copula fitted on the half $I_a$, with the tree selected on this half from weighted Kendall's $\tau$ as in \citet{dissmann2013selecting}, and with local polynomials of degree zero. The held-out score
\begin{equation}\label{eq:score}
\ell_{\mathrm{c}}(m) = \frac{1}{2} \sum_{(a, b) \in \{(1, 2), (2, 1)\}} \frac{\sum_{i \in I_b} w_i \log \widehat{c}^{(a)}_m(\mathbf{u}_i)}{\sum_{i \in I_b} w_i}
\end{equation}
measures how much better than the independence copula, whose score is $0$, the learned dependence describes points it has not seen. The selected multiplier $\widehat{m}$ maximises $\ell_{\mathrm{c}}$ over a geometric grid of ratio $1.5$ within $[1/2, 64]$, centred at the first iteration on $1$ and afterwards on the value selected at the previous iteration. As $m$ grows, each pair copula tends to the independence copula, so that a large $\widehat{m}$ indicates that the data support little dependence. The copula weight $\kappa$ then maximises $\sum_i w_i \log\big((1 - \kappa)\, \widehat{c}_i + \kappa\big)$, where $\widehat{c}_i$ is the held-out value of the selected copula at $\mathbf{u}_i$, by the same EM iterations as for $\lambda_j$. Unlike the score~\eqref{eq:score}, which gives the same weight to the two halves, this criterion uses, as~\eqref{eq:lambda} does, the weights $w_i$ normalised over the whole sample; and since $\kappa$ is estimated on the same held-out values as $\widehat{m}$, its estimate may be slightly optimistic, that is, biased towards $0$. Finally, the tree copula $c_{\mathcal{T}}$ used in~\eqref{eq:q} is refitted on the whole sample, with a tree selected again on this sample and the multiplier $\widehat{m}$, which multiplies the default bandwidth for this sample size.

\subsection{The algorithm}\label{sec:algorithm}

Algorithm~\ref{alg:main} assembles these ingredients within the iCE scheme. At each iteration $k$, it draws $N$ points from the current auxiliary density $q_{k-1}$, evaluates $G$ at these points, and fits the next auxiliary density $q_k$, of the form~\eqref{eq:q}, to a weighted sample that approximates the smoothed target $\pi_k$ of~\eqref{eq:smooth}. It departs from the original scheme in three respects: the family of the auxiliary densities, the recycling of the draws of the previous iteration, and the final estimate.

\begin{algorithm}[t]
\caption{Defensive nonparametric iCE}\label{alg:main}
\begin{algorithmic}[1]
\Require density $f = \prod_j f_j$, function $G$, sample sizes $N$ and $M$, target coefficient of variation $\delta$
\State $q_0 \gets f$, \quad $\sigma_0 \gets +\infty$
\For{$k = 1, 2, \dots$}
  \State draw $N$ points from $q_{k-1}$ and evaluate $G$ at these points
  \State if $k \ge 2$, pool them with the $N$ points of iteration $k-1$; the pooled points follow $\bar{q}_k = \frac{1}{2}(q_{k-2} + q_{k-1})$ for $k \ge 2$, and $\bar{q}_1 = q_0$
  \If{$k \ge 2$ and $\widehat{\mathrm{cv}}_k \le \delta$, with $\widehat{\mathrm{cv}}_k$ the stopping criterion~\eqref{eq:stopcv}}
     \State \textbf{break}
  \EndIf
  \State choose $\sigma_k < \sigma_{k-1}$ such that the ratios $\Phi(-G/\sigma_k) / \Phi(-G/\sigma_{k-1})$ on the $N$ new points have the coefficient of variation~$\delta$
  \State compute the weights $w_i \propto \pi_k(\mathbf{x}_i) / \bar{q}_k(\mathbf{x}_i)$ of the pooled points
  \State temper the weights if their $\ESS$ is below $20\%$ of the pooled sample size, and discard the points of smallest weight that carry $0.1\%$ of the total weight; $n$ points remain
  \State fit $q_k$ of the form~\eqref{eq:q} to the resulting weighted sample (Sections~\ref{sec:marginals} and~\ref{sec:defence})
\EndFor
\State draw $M$ new points from $q_{k-1}$, and return the estimate~\eqref{eq:cvhat} computed on these points and on the $N$ points of the last iteration
\end{algorithmic}
\end{algorithm}

\paragraph{Recycling (line 4).} The auxiliary density $q_k$ is fitted on the draws of the last two iterations rather than of the last one only, which doubles the size of the weighted sample at no extra cost. These draws come from $q_{k-2}$ and $q_{k-1}$, and they are weighted as draws from the equal mixture $\bar{q}_k$ of these two densities, following the deterministic mixture weighting of multiple importance sampling \citep{veach1995optimally,elvira2019generalized}. This weighting is an approximation here: $q_{k-1}$ is fitted on the points it reweights, so that it is not a proposal chosen independently of them. The final estimate of line~13, on the $M$ fresh draws, is not affected. Computing $\bar{q}_k$ at the pooled points requires evaluating both $q_{k-2}$ and $q_{k-1}$ at all of them, but no evaluation of $G$.

\paragraph{Stopping criterion (line 5).} As in iCE, the algorithm stops when the current target $\pi_{k-1}$ is close enough to $q^\star$. Since $q^\star / \pi_{k-1}$ is proportional to the ratio $r = \ind_A / \Phi(-G/\sigma_{k-1})$, the two densities are close when $r$ varies little under $\pi_{k-1}$. We estimate the coefficient of variation of $r$ under $\pi_{k-1}$ on the pooled points, with the normalised importance weights $\bar{w}_i \propto \pi_{k-1}(\mathbf{x}_i) / \bar{q}_k(\mathbf{x}_i)$ of these points with respect to $\pi_{k-1}$:
\begin{equation}\label{eq:stopcv}
\widehat{\mathrm{cv}}_k = \frac{1}{\bar{r}} \Big( \sum_i \bar{w}_i (r_i - \bar{r})^2 \Big)^{1/2},
\qquad r_i = \frac{\ind_A(\mathbf{x}_i)}{\Phi(-G(\mathbf{x}_i)/\sigma_{k-1})},
\qquad \bar{r} = \sum_i \bar{w}_i r_i .
\end{equation}
The algorithm stops when $\widehat{\mathrm{cv}}_k \le \delta$, with the convention $\widehat{\mathrm{cv}}_k = +\infty$ when $\bar{r} = 0$, that is, when no pooled point falls in $A$, as in the first iterations. Using the $2N$ pooled points rather than the $N$ new ones makes this test more stable.

\paragraph{Next target (line 8).} The ratios $\Phi(-G/\sigma_k) / \Phi(-G/\sigma_{k-1})$ are proportional to $\pi_k / \pi_{k-1}$. As in iCE, requiring their coefficient of variation to be equal to $\delta$ keeps the next target close enough to the current one. The value of $\sigma_k$ is found by bisection on $\log \sigma$, without new evaluations of $G$, with the convention $\Phi(-G/\sigma_0) = 1/2$.

\paragraph{Weighted sample (lines 9 and 10).} The pooled points receive the importance weights $w_i \propto \pi_k(\mathbf{x}_i) / \bar{q}_k(\mathbf{x}_i)$. If their effective sample size is below $20\%$ of the pooled sample size, they are tempered as $w_i^\eta$, with the largest $\eta \in (0,1]$ that brings it to $20\%$; this prevents a few points from dominating the fit when two successive targets differ too much. With $\eta < 1$, the weighted sample no longer approximates $\pi_k$, but the density proportional to $\pi_k^\eta\, \bar{q}_k^{1 - \eta}$, between the current auxiliary densities and $\pi_k$, so that the fit moves only part of the way towards $\pi_k$. With this tempering, no point carried more than about $5\%$ of the total weight in our experiments. The points of smallest weight that together carry $0.1\%$ of the total weight are then discarded, while keeping at least $10 d$ points, since they only slow down the fit, and the weights are renormalised.

\paragraph{Final estimate (line 13).} The final estimate uses the $N$ points of the last iteration and $M$ new ones, which all follow the final auxiliary density $q_{k-1}$:
\begin{equation}\label{eq:cvhat}
\widehat{p} = \frac{1}{N + M} \sum_{i=1}^{N+M} \ind_A(\mathbf{x}_i) \, \frac{f(\mathbf{x}_i)}{q_{k-1}(\mathbf{x}_i)}, \qquad \cvhat = \frac{\widehat{\mathrm{sd}}}{\sqrt{N + M}\; \widehat{p}},
\end{equation}
where $\widehat{\mathrm{sd}}$ is the empirical standard deviation of the $N + M$ terms of the sum. Given $q_{k-1}$, the part of~\eqref{eq:cvhat} computed on the $M$ new points is an unbiased IS estimate. The part computed on the $N$ points of the last iteration is unbiased only approximately: these points also entered the stopping test, which creates a dependence between the decision to stop and the estimate. No significant bias was detected in the experiments of Section~\ref{sec:experiments}. The stopping rule may however favour iterations whose draws have a small dispersion, which can make $\cvhat$ slightly optimistic; we did not isolate this effect, which could be done by comparing $\cvhat$ on the $M$ new points with $\cvhat$ on the $N$ points of the last iteration.

The constants of the algorithm and of the fit are listed in Table~\ref{tab:constants}. They are generic, set once, and kept unchanged in all the experiments of Section~\ref{sec:experiments}; only the sample sizes $N$ and $M$ depend on the computational budget.

\begin{table}[t]
\centering
\caption{Constants of Algorithm~\ref{alg:main}, kept unchanged in all the experiments.}\label{tab:constants}
\begin{tabular}{@{}ll@{}}
\toprule
Constant & Value \\
\midrule
target coefficient of variation of iCE, $\delta$ & $1.5$, as in \citet{uribe2021cross} \\
probabilities of the generalized Pareto thresholds & $0.1$ and $0.9$ \\
range of the generalized Pareto shape $\xi$ & $[0, 1]$ \\
number of pooled iterations & $2$ \\
minimal $\ESS$ before tempering & $20\%$ of the pooled sample size \\
retained weight mass & $99.9\%$, at least $10d$ points \\
grid and range of the copula bandwidth multiplier & factor $1.5$, range $[1/2, 64]$ \\
\bottomrule
\end{tabular}
\end{table}

\section{Analysis of the auxiliary family in high dimension}\label{sec:theory}

Importance sampling is known to degrade in high dimension. With a Gaussian auxiliary density, for instance, the covariance matrix must be estimated, and even with draws from $q^\star$, a sample size $n \gg d^2$ ensures that the estimator remains efficient, a threshold that is sharp when the draws are Gaussian \citep{beh2025insight}; when the covariance matrix is estimated by IS, the required sample size also grows superlinearly with $d$ \citep{beh2025phase}. Otherwise, a few draws carry almost all the weight.

This section explains why the family~\eqref{eq:q} is suited to high dimension. It bears on a given density $q$ of this family, not on the density learned by Algorithm~\ref{alg:main}: it shows what the family can represent, and which divergence each component of the algorithm is meant to control, but not that the algorithm learns the best density of the family. When $q$ is learned, the results below apply conditionally on the fit, to the $M$ new draws of the last step of Algorithm~\ref{alg:main}, with $n = M$; the $N$ draws of the last iteration are also independent of the fit, but they enter the stopping test, so that the estimator~\eqref{eq:cvhat}, which pools the $N + M$ draws, is not exactly covered (Section~\ref{sec:algorithm}). By Lemma~\ref{lem:criteria}, it suffices that the divergences $\KL(q^\star \,\|\, q)$, $\chi^2(q^\star \,\|\, q)$ and $\chi^2(f \,\|\, q)$ remain bounded as $d$ grows; crude Monte Carlo, for which $\KL(q^\star \,\|\, f) = \log(1/p)$ and $\chi^2(q^\star \,\|\, f) = 1/p - 1$, serves as the baseline. We bound these divergences for a given density $q$ of the form~\eqref{eq:q}, in four steps, each of which motivates one component of the algorithm.
\begin{itemize}
\item Section~\ref{sec:theory-decomposition} splits the divergence from a target into $d$ one-dimensional marginal terms and one dependence term, from standard identities (Lemma~\ref{lem:decomposition}).
\item Section~\ref{sec:theory-inactive} shows that the coordinates on which the event does not depend only contribute one-dimensional factors to the variance, which vanish when $\lambda_j = 1$ or $\widehat{g}_j = f_j$ (Proposition~\ref{prop:inactive} and Corollary~\ref{cor:inactive}).
\item Section~\ref{sec:theory-certified} extends this result to the coordinates with a small influence on the event (Proposition~\ref{prop:certified} and Corollary~\ref{cor:certified}).
\item Section~\ref{sec:theory-halfspace} shows that, for half-space events driven by many coordinates, the product of the marginals of $q^\star$ captures most of its divergence from $f$ (Proposition~\ref{prop:halfspace}).
\end{itemize}
Each subsection ends with the consequences of its results for Algorithm~\ref{alg:main}. The proofs are given in Appendix~\ref{app:proofs}.

\subsection{Marginal and dependence parts of the divergence}\label{sec:theory-decomposition}

The Sklar form of~\eqref{eq:q} separates the marginals from the dependence, and the divergence from any target, in particular from $q^\star$, splits in the same way. The total correlation \citep{watanabe1960} of a density $h$ on $\R^d$ with marginals $h_1, \dots, h_d$ is
\[
  \TC(h) = \KL\left( h \,\middle\|\, \prod_{j=1}^d h_j \right).
\]
It vanishes if and only if the coordinates are independent under $h$, and it is equal to $\int c \log c$, where $c$ is the copula density of $h$ \citep{ma2011}. We write $q = (1 - \kappa)\, q_{\mathcal{T}} + \kappa\, q_\perp$, where
\[
  q_\perp = \prod_{j=1}^d \widetilde{q}_j, \qquad
  q_{\mathcal{T}} = c_{\mathcal{T}}\big( \widetilde{Q}_1, \dots, \widetilde{Q}_d \big)\, q_\perp
\]
are the product of the marginals and the density with the tree copula.

\begin{lemma}\label{lem:decomposition}
Let $q$ be a density of the form~\eqref{eq:q}, and let $h$ be a probability density on $\R^d$ with marginals $h_1, \dots, h_d$. Whenever the terms on the right-hand side are finite,
\begin{equation}\label{eq:split-general}
  \KL(h \,\|\, q) = \underbrace{\sum_{j=1}^d \KL(h_j \,\|\, \widetilde{q}_j)}_{\textup{marginal part}} + \underbrace{\TC(h)\vphantom{\sum_{j=1}^d}}_{\textup{dependence part}} - \underbrace{\E_h \log\Big[ (1 - \kappa)\, c_{\mathcal{T}}\big( \widetilde{Q}_1(X_1), \dots, \widetilde{Q}_d(X_d) \big) + \kappa \Big]}_{\textup{copula term}},
\end{equation}
where $\mathbf{X} = (X_1, \dots, X_d)$ is drawn from $h$. Moreover, for any $j \in \{1, \dots, d\}$,
\begin{align}
  \KL(q^\star \,\|\, f) = \log\frac{1}{p} &= \sum_{j=1}^d \KL(q^\star_j \,\|\, f_j) + \TC(q^\star),
  \label{eq:split-p}\\
  \KL(q^\star \,\|\, q_\perp) &= \sum_{j=1}^d \KL(q^\star_j \,\|\, \widetilde{q}_j) + \TC(q^\star),
  \label{eq:split-qperp}\\
  \KL(q^\star \,\|\, q) &\le
  \big[ \kappa\, \KL(q^\star \,\|\, q_\perp) + (1 - \kappa)\, \KL(q^\star \,\|\, q_{\mathcal{T}}) \big]
  \wedge \big[ \KL(q^\star \,\|\, q_\perp) + \log(1/\kappa) \big],
  \label{eq:split-kappa}\\
  \KL(q^\star_j \,\|\, \widetilde{q}_j) &\le
  \lambda_j\, \KL(q^\star_j \,\|\, f_j) + (1 - \lambda_j)\, \KL(q^\star_j \,\|\, \widehat{g}_j),
  \label{eq:split-lambda}
\end{align}
where $q^\star_1, \dots, q^\star_d$ are the marginals of $q^\star$.
\end{lemma}

\paragraph{Link with the fit of Section~\ref{sec:defence}.} With $h = \pi_k$, the left-hand side of~\eqref{eq:split-general} is, up to the entropy of $\pi_k$, which does not depend on $q$, minus the cross-entropy criterion~\eqref{eq:ce} that Algorithm~\ref{alg:main} maximises at iteration $k$. The identity shows how this criterion depends on the components of $q$. Each marginal term depends only on $\lambda_j$ and $\widehat{g}_j$; the total correlation $\TC(\pi_k)$ does not depend on $q$; and the copula term depends on $\kappa$, on $c_{\mathcal{T}}$, and on the marginals only through the pseudo-observations $\widetilde{Q}_j(X_j)$. The fit of Section~\ref{sec:defence} follows this structure. With $\kappa = 1$, the criterion splits into $d$ one-dimensional problems, and the held-out log-likelihood~\eqref{eq:lambda} is an out-of-sample estimate of the $j$-th of them, that is, of $-\KL(\pi_{k,j} \,\|\, \widetilde{q}_j)$ up to a constant, where $\pi_{k,j}$ is the $j$-th marginal of $\pi_k$ (or of its tempered version, when the weights are tempered at line~10 of Algorithm~\ref{alg:main}). The smoothing and the weight of the copula are then chosen, given the marginals, to maximise out-of-sample estimates of the copula term: the score~\eqref{eq:score} for the smoothing, with $\kappa = 0$, and the criterion of $\kappa$ for the weight. This sequential estimation does not maximise the criterion jointly, since the copula term also depends on the marginals, but each step improves one term of~\eqref{eq:split-general}.

\paragraph{What each component can achieve.} Since the left-hand side of~\eqref{eq:split-general} is nonnegative, the copula term is at most $\TC(h)$ when the marginals are exact, $\widetilde{q}_j = h_j$. The marginals can thus remove the marginal part of the divergence, and only the copula can remove the dependence part $\TC(h)$, which no product density can reduce, by~\eqref{eq:split-qperp}. For $h = q^\star$, the identity~\eqref{eq:split-p} splits the divergence $\log(1/p)$ of crude Monte Carlo into a marginal part, which measures how much the event shifts each coordinate, and the dependence part $\TC(q^\star)$, which measures how much the event couples the coordinates. The bounds~\eqref{eq:split-kappa} and~\eqref{eq:split-lambda} show what the defensive weights cost: an unreliable copula increases the divergence by at most $\log(1/\kappa)$ with respect to the product of the marginals, a large $\kappa$ costs little when $\TC(q^\star)$ is small, and the marginal weight $\lambda_j$ interpolates between the divergences of $f_j$ and $\widehat{g}_j$. The next three subsections bound the marginal and dependence parts, according to how the event depends on the coordinates.

\subsection{Events that depend on a few coordinates}\label{sec:theory-inactive}

In many applications, the event depends on a few coordinates only, and we call the other coordinates inactive. We show that, thanks to the Sklar form of~\eqref{eq:q}, the inactive coordinates do not enter the importance weights through a $d$-dimensional object, such as a covariance matrix, but through one-dimensional factors of mean $1$, whose total effect remains bounded when the sum of their one-dimensional divergences does. Let $J \subset \{1, \dots, d\}$ be a set of $d_0 = |J|$ coordinates, with complement $J^c$. We write $\mathbf{x}_J = (x_j)_{j \in J}$, $f_J = \prod_{j \in J} f_j$ and $q_{\perp,J} = \prod_{j \in J} \widetilde{q}_j$, and we consider two conditions.

\begin{hyp}\label{H:inactive}
The event only depends on the coordinates in $J$: there exists a set $A_J \subset \R^{d_0}$ such that $A = \{\mathbf{x} : \mathbf{x}_J \in A_J\}$.
\end{hyp}

\begin{hyp}\label{H:copula}
The copula only couples the coordinates in $J$: there exists a copula density $c_J$ on $[0,1]^{d_0}$ such that $c_{\mathcal{T}}(\mathbf{u}) = c_J(\mathbf{u}_J)$ for any $\mathbf{u} \in [0,1]^d$.
\end{hyp}

Under these two conditions, both densities split into a part on $J$ and a product over $J^c$,
\[
  q^\star = q^\star_J \otimes \prod_{j \in J^c} f_j, \qquad
  q = q_J \otimes \prod_{j \in J^c} \widetilde{q}_j,
\]
with $q^\star_J = \ind_{A_J} f_J / p$, $q_J = \big[ (1 - \kappa)\, c_J(\widetilde{Q}_J) + \kappa \big]\, q_{\perp,J}$ and $\widetilde{Q}_J(\mathbf{x}_J) = (\widetilde{Q}_j(x_j))_{j \in J}$.

\begin{proposition}\label{prop:inactive}
Assume~\hypref{H:inactive} and~\hypref{H:copula}, and let $\mathbf{X}_1, \dots, \mathbf{X}_n$ be independent draws from $q$. Then, for any $n \ge 1$,
\[
  \frac{\widehat{p}}{p} = \frac{1}{n} \sum_{i=1}^n \frac{q^\star_J}{q_J}(\mathbf{X}_{i,J})\, R_i, \qquad
  R_i = \prod_{j \in J^c} \frac{f_j(X_{ij})}{\widetilde{q}_j(X_{ij})},
\]
where $\mathbf{X}_{i,J}$ and $R_i$ are independent and $\E[R_i] = 1$. Moreover, the following properties hold.
\begin{enumerate}
\item[(i)] If $\lambda_j = 1$ for any $j \in J^c$, then $\widehat{p}$ is the IS estimator of the $d_0$-dimensional problem with density $f_J$, event $A_J$ and auxiliary density $q_J$. Its distribution does not depend on $d$.
\item[(ii)] For $(h, h_J) \in \{(q^\star, q^\star_J), (f, f_J)\}$, we have
  \begin{align*}
    1 + \chi^2(h \,\|\, q) &= \big( 1 + \chi^2(h_J \,\|\, q_J) \big) \prod_{j \in J^c} \big( 1 + \chi^2(f_j \,\|\, \widetilde{q}_j) \big),\\
    \KL(q^\star \,\|\, q) &= \KL(q^\star_J \,\|\, q_J) + \sum_{j \in J^c} \KL(f_j \,\|\, \widetilde{q}_j).
  \end{align*}
\item[(iii)] For any $j \in J^c$, we have
  \begin{align*}
    \chi^2(f_j \,\|\, \widetilde{q}_j) &\le (1 - \lambda_j)\, \chi^2(f_j \,\|\, \widehat{g}_j) \wedge \left( \frac{1}{\lambda_j} - 1 \right),\\
    \KL(f_j \,\|\, \widetilde{q}_j) &\le (1 - \lambda_j)\, \KL(f_j \,\|\, \widehat{g}_j) \wedge \log \frac{1}{\lambda_j}.
  \end{align*}
\item[(iv)] Under~\hypref{H:inactive} alone, the relations of~(ii) hold as upper bounds with $q_{\perp,J}$ in place of $q_J$, at the price of an additional term $\log(1/\kappa)$ in the $\KL$ relation and an additional factor $1/\kappa$ in the relations for $1 + \chi^2$.
\end{enumerate}
\end{proposition}

Each importance weight thus splits into a part on the $d_0$ coordinates that drive the event and one factor $f_j/\widetilde{q}_j$, of mean $1$, per inactive coordinate. Such a coordinate has no effect if $\lambda_j = 1$: the estimator then behaves exactly as if it were absent. Otherwise, it multiplies the sample size needed for a given coefficient of variation by $1 + \chi^2(f_j \,\|\, \widetilde{q}_j)$, which is at most $1/\lambda_j$, and close to $1$ when $\widehat{g}_j$ is close to $f_j$. The dimension thus enters through a sum of one-dimensional terms, and not through a $d$-dimensional object such as the covariance matrix of a Gaussian auxiliary density. The natural condition is therefore the following one.

\begin{hyp}\label{H:marginals}
The inactive coordinates have a bounded total divergence:
\[
  \sup_d \sum_{j \in J^c} \chi^2(f_j \,\|\, \widetilde{q}_j) < \infty .
\]
\end{hyp}

By Proposition~\ref{prop:inactive}(iii), the condition~\hypref{H:marginals} holds as soon as $\sup_d \sum_{j \in J^c} (1 - \lambda_j)\, \chi^2(f_j \,\|\, \widehat{g}_j) < \infty$. We summarise the above discussion with the following corollary.

\begin{corollary}\label{cor:inactive}
Under the assumptions of Proposition~\ref{prop:inactive}, assume~\hypref{H:marginals} and that $\chi^2(q^\star_J \,\|\, q_J)$ and $\chi^2(f_J \,\|\, q_J)$ are bounded in $d$. Then there exists $C < \infty$, which only depends on these bounds, such that $\E\big[ (\widehat{p}/p - 1)^2 \big] \le C/n$ for any $n \ge 1$. Moreover, $\widehat{p}$ is consistent and the importance weights do not degenerate for any $n \to \infty$. The same conclusions hold without~\hypref{H:copula} if $\inf_d \kappa > 0$, with $q_{\perp,J}$ in place of $q_J$.
\end{corollary}

The coefficient of variation is therefore of order $n^{-1/2}$, with a constant that does not grow with $d$. In practice, \hypref{H:copula} does not hold exactly, since the tree of Section~\ref{sec:defence} connects all the coordinates and each of its edges carries a nonparametric pair copula. Without~\hypref{H:copula}, the constant is multiplied by $1/\kappa$. This factor comes from the crude bound $q \ge \kappa\, q_\perp$, which ignores the tree copula, and it is far from sharp (Section~\ref{sec:summary}). The structure of the tree gives a better bound when the active coordinates form a subtree.

\begin{remark}[Tree copulas without~\hypref{H:copula}]\label{rem:tree}
Assume~\hypref{H:inactive}, and that the restriction $\mathcal{T}_J$ of $\mathcal{T}$ to $J$ is connected, which holds for instance when $\mathcal{T}$ is a maximum spanning tree for $|\tau|$ and the pairs within $J$ are more dependent than the pairs that involve $J^c$. Each $j \in J^c$ then has a parent $\mathrm{pa}(j)$, its neighbour on the path from $j$ to $J$ in $\mathcal{T}$. Since the pair copulas have uniform margins (Section~\ref{sec:copulas}), $q_{\mathcal{T}}$ has the conditional densities
\[
  q_{j \mid \mathrm{pa}(j)}(x_j \mid y) = \widetilde{q}_j(x_j)\, c_{j\, \mathrm{pa}(j)}\big( \widetilde{Q}_j(x_j), \widetilde{Q}_{\mathrm{pa}(j)}(y) \big), \qquad j \in J^c,
\]
and, with $q_{\mathcal{T}, J}$ the marginal of $q_{\mathcal{T}}$ on $J$ and $\mathbf{Y}$ drawn from $q^\star$,
\begin{align}
  \KL(q^\star \,\|\, q) \le{}& (1 - \kappa) \Big[ \KL(q^\star_J \,\|\, q_{\mathcal{T}, J}) + \sum_{j \in J^c} \E\, \KL\big( f_j \,\big\|\, q_{j \mid \mathrm{pa}(j)}(\cdot \mid Y_{\mathrm{pa}(j)}) \big) \Big] \nonumber\\
  &+ \kappa \Big[ \KL(q^\star_J \,\|\, q_{\perp, J}) + \sum_{j \in J^c} \KL(f_j \,\|\, \widetilde{q}_j) \Big].
  \label{eq:tree-bound}
\end{align}
Each inactive coordinate thus still contributes a one-dimensional term, now conditional on its parent, and the factor $1/\kappa$ disappears. This term vanishes when $\widetilde{q}_j = f_j$ and $c_{j\, \mathrm{pa}(j)} = 1$, which a large bandwidth multiplier approaches.
\end{remark}

\paragraph{Consequences for Algorithm~\ref{alg:main}.} Proposition~\ref{prop:inactive} explains the role of the marginal weights. Along an inactive coordinate, the target does not depart from $f$: the held-out criterion~\eqref{eq:lambda} then favours values of $\lambda_j$ close to $1$, and the coordinate has no effect when $\lambda_j = 1$. In any case, $\chi^2(f_j \,\|\, \widetilde{q}_j) \le (1-\lambda_j)\chi^2(f_j\|\widehat g_j)$ remains small, and finite for Gaussian marginals $f_j$ because the tails of $\widehat{g}_j$ are at least as heavy as an exponential, which is one of the reasons for the constraint $\xi \ge 0$. The condition~\hypref{H:marginals} requires that these terms do not accumulate. At a fixed sample size they do not vanish unless $\lambda_j = 1$, since the generalized Pareto tails of $\widehat{g}_j$ cannot match Gaussian tails: $\chi^2(f_j \,\|\, \widehat{g}_j)$ is then about $4 \cdot 10^{-3}$ even with an exact body, and the unpenalised criterion can leave $\lambda_j < 1$, so that the sum in~\hypref{H:marginals} grows with the number of inactive coordinates. The bounds are therefore not uniform in $d$ at a fixed sample size; they show that an inactive coordinate costs a small one-dimensional term rather than the error of a $d$-dimensional estimate, and setting $\lambda_j = 1$ when the gain $\ell_j(\lambda_j) - \ell_j(1)$ is below a noise level would remove it. Finally, the copula weight $\kappa$ keeps the constant of Corollary~\ref{cor:inactive} finite when the learned tree does not satisfy~\hypref{H:copula}, and the bound~\eqref{eq:tree-bound} does without the factor $1/\kappa$ when the active coordinates form a subtree.

\subsection{Coordinates with a small influence}\label{sec:theory-certified}

The stopping rule of Algorithm~\ref{alg:main} (line~5) is an empirical version of the condition
\begin{equation}\label{eq:stop}
  \frac{\mathrm{Var}_{\pi_\sigma}(r)}{\E_{\pi_\sigma}(r)^2} \le \delta^2, \qquad
  r = \frac{\ind_A}{\Phi(-G/\sigma)} .
\end{equation}
It transfers a bound on the divergence from $\pi_\sigma$ into a bound on the divergence from $q^\star$.

\begin{lemma}\label{lem:target}
Assume~\eqref{eq:stop}. Then $q^\star \le C\, \pi_\sigma$ with $C = 2 p_\sigma / p \le 2(1 + \delta^2)$, and for any density $q$ such that $\KL(\pi_\sigma \,\|\, q) < \infty$,
\begin{equation}\label{eq:target-transfer}
  \KL(q^\star \,\|\, q) \le \log C + C \big( \KL(\pi_\sigma \,\|\, q) + 1 \big).
\end{equation}
\end{lemma}

With $\delta = 1.5$ (Table~\ref{tab:constants}), we get $C \le 6.5$; $C$ can also be checked after the run, since the weighted mean $\bar r$ of the ratios of the stopping test estimates $\E_{\pi_\sigma}(r) = p/p_\sigma$, so that $C$ is estimated by $2/\bar r$.

The condition~\hypref{H:inactive} is strict, as it requires that the event does not depend at all on the coordinates in $J^c$. When $G$ is differentiable and $f$ is the standard Gaussian density, it can be replaced by a condition on sensitivities, through a logarithmic Sobolev inequality \citep{zahm2022}. The inequality requires a smooth target, so we work with the last smoothed target of Algorithm~\ref{alg:main}, $\pi_\sigma = \Phi(-G/\sigma) f / p_\sigma$ with $p_\sigma = \int \Phi(-G/\sigma) f$, rather than with $q^\star$. This costs little: once the population version~\eqref{eq:stop} of the stopping criterion holds, Lemma~\ref{lem:target} transfers a bound on $\KL(\pi_\sigma \,\|\, q)$ to a bound on $\KL(q^\star \,\|\, q)$. We use the sensitivity indices
\[
  \zeta_j = \frac{1}{\sigma^2}\, \E_{\pi_\sigma}\left[ \left( \frac{\varphi}{\Phi}\left( -\frac{G}{\sigma} \right) \partial_j G \right)^2 \right],
  \qquad j \in \{1, \dots, d\}.
\]
The index $\zeta_j$ is the mean square, under the target, of the derivative of $\log \Phi(-G/\sigma)$ along the $j$-th coordinate. It measures how much this coordinate moves the smoothed indicator of $A$ where the target puts its mass, and it vanishes when $G$ does not depend on $x_j$. These indices are never computed; they only enter the analysis. They depend on the final smoothing parameter. When the boundary $\{G = 0\}$ is regular, the mass of $\pi_\sigma$ that contributes to $\zeta_j$ concentrates on a layer of width $O(\sigma)$ around it, which cancels one factor of $1/\sigma$, so that $\zeta_j$ grows like $1/\sigma$ rather than $1/\sigma^2$ for a given $G$; the rate $1/\sigma^2$ is reached only in degenerate cases, such as a piecewise-constant $G$. The bounds below are therefore informative when the derivatives $\partial_j G$, $j \in J^c$, are small compared with $\sqrt{\sigma}$ near $\{G = 0\}$. We write $\pi_{\sigma,J}$ and $\pi_{\sigma,j}$ for the marginals of $\pi_\sigma$ on the coordinates in $J$ and on the $j$-th coordinate, and $f_{J^c} = \prod_{j \in J^c} f_j$.

\begin{proposition}\label{prop:certified}
Assume that $f$ is the standard Gaussian density, that $G$ is continuously differentiable, that $\E_f \|\nabla \log \Phi(-G/\sigma)\|^2 < \infty$, and that the terms of~\eqref{eq:certified-identity} are finite. Then, for any $J \subset \{1, \dots, d\}$ and any density $q = q_J \otimes \prod_{j \in J^c} \widetilde{q}_j$, with $\Delta_j = \KL(\pi_{\sigma,j} \,\|\, \widetilde{q}_j) - \KL(\pi_{\sigma,j} \,\|\, f_j)$,
\begin{align}
  \KL(\pi_\sigma \,\|\, q)
  &= \KL(\pi_{\sigma,J} \,\|\, q_J) + \KL\big( \pi_\sigma \,\|\, \pi_{\sigma,J} \otimes f_{J^c} \big)
  + \sum_{j \in J^c} \Delta_j
  \label{eq:certified-identity}\\
  &\le \KL(\pi_{\sigma,J} \,\|\, q_J) + \frac{1}{2} \sum_{j \in J^c} \zeta_j
  + \sum_{j \in J^c} \Delta_j,
  \label{eq:certified-bound}
\end{align}
and $\KL(\pi_{\sigma,j} \,\|\, f_j) \le \zeta_j/2$ for any $j$. If moreover $\widetilde{q}_j = \lambda_j f_j + (1 - \lambda_j)\, \widehat{g}_j$, then $\Delta_j \le (1 - \lambda_j)\, \KL(\pi_{\sigma,j} \,\|\, \widehat{g}_j)$, and $\Delta_j \le 0$ when $\lambda_j$ minimises $\KL(\pi_{\sigma,j} \,\|\, \widetilde{q}_j)$ over $[0, 1]$.
\end{proposition}

Treating the coordinates of $J^c$ as inactive thus costs at most half the sum of their sensitivities, plus the one-dimensional differences $\Delta_j$, so that coordinates with a small influence behave like inactive ones. The difference $\Delta_j$ vanishes when $\lambda_j = 1$, and it is negative when the auxiliary marginal is closer to the marginal of the target than $f_j$ is. Under~\hypref{H:copula}, the density~\eqref{eq:q} has the required product form; otherwise, Proposition~\ref{prop:certified} applies to $q_\perp$, at the price of the additional term $\log(1/\kappa)$. We obtain a version of Corollary~\ref{cor:inactive} in which $G$ may depend on all the coordinates.

\begin{corollary}\label{cor:certified}
Under the assumptions of Proposition~\ref{prop:certified}, assume that the stopping condition~\eqref{eq:stop} of iCE holds, and assume moreover~\hypref{H:copula} and
\[
  \sup_d \left[ \KL(\pi_{\sigma,J} \,\|\, q_J) + \frac{1}{2} \sum_{j \in J^c} \zeta_j
  + \sum_{j \in J^c} (1 - \lambda_j)\, \KL(\pi_{\sigma,j} \,\|\, \widehat{g}_j) \right] < \infty .
\]
Then $\widehat{p}$ is consistent for any $n \to \infty$. If each $\lambda_j$, $j \in J^c$, minimises $\KL(\pi_{\sigma,j} \,\|\, \widetilde{q}_j)$ over $[0, 1]$, the last sum can be removed from this condition. The same conclusions hold without~\hypref{H:copula} if $\inf_d \kappa > 0$, with $q_{\perp,J}$ in place of $q_J$.
\end{corollary}

\paragraph{Consequences for Algorithm~\ref{alg:main}.} Corollary~\ref{cor:certified} clarifies the choice of the marginal weights for the coordinates with a small influence. Whatever $\lambda_j$, treating such a coordinate as inactive costs at most $\zeta_j/2$; learning its marginal then changes the divergence by $\Delta_j$. Since the held-out criterion~\eqref{eq:lambda} estimates $-\KL(\pi_{\sigma,j} \,\|\, \widetilde{q}_j)$ up to a constant at the iteration that fits the final auxiliary density (Section~\ref{sec:theory-decomposition}), its maximiser estimates the weight that makes $\Delta_j$ as small as possible, and nonpositive. A coordinate with a small sensitivity, whose learned marginal is mostly noise, therefore tends to keep a weight close to $1$, while a coordinate with a large sensitivity tends to be learned.

\subsection{Events driven by many coordinates: half-spaces}\label{sec:theory-halfspace}

This last situation may seem the hardest one for a family built coordinate by coordinate: the event depends on many coordinates, each with a small influence, so that no coordinate stands out and the event couples all of them. One may then expect the product of the marginals of $q^\star$ to be a poor approximation of $q^\star$. We show on half-spaces that this is not the case. Let $f$ be the standard Gaussian density on $\R^d$, let $\mathbf{v} \in \R^d$ be a unit vector with $v_\infty = \max_j |v_j| < 1$, and let $A = \{\mathbf{x} : \langle \mathbf{v}, \mathbf{x} \rangle \ge \alpha\}$; a small $v_\infty$ means that no coordinate has a large influence. With $V$ a standard normal variable, $p = \Prob(V \ge \alpha)$, and we set
\[
  \mu_\alpha = \E(V \mid V \ge \alpha), \qquad
  \sigma_\alpha^2 = \mathrm{Var}(V \mid V \ge \alpha) \in (0, 1), \qquad
  \varepsilon(\mathbf{v}) = \frac{v_\infty^2}{4(1 - v_\infty^2)}.
\]

\begin{proposition}\label{prop:halfspace}
For any $d \ge 2$, we have
\begin{equation}\label{eq:halfspace-marginals}
  \frac{\mu_\alpha^2}{2} \le \sum_{j=1}^d \KL(q^\star_j \,\|\, \varphi) \le \frac{\mu_\alpha^2 + \sigma_\alpha^2}{2} + \varepsilon(\mathbf{v}),
\end{equation}
and consequently
\begin{equation}\label{eq:halfspace-tc}
  \log \frac{1}{p} - \frac{\mu_\alpha^2 + \sigma_\alpha^2}{2} - \varepsilon(\mathbf{v}) \le \TC(q^\star) \le \log \frac{1}{p} - \frac{\mu_\alpha^2}{2} .
\end{equation}
Moreover, any product density $q = \prod_j \widetilde{q}_j$ satisfies $\KL(q^\star \,\|\, q) \ge \TC(q^\star)$, with equality if and only if $\widetilde{q}_j = q^\star_j$ almost everywhere for all $j$.
\end{proposition}

\begin{corollary}\label{cor:halfspace}
Under the assumptions of Proposition~\ref{prop:halfspace}, as $\alpha \to \infty$ and $v_\infty \to 0$, which requires $d \to \infty$ since $v_\infty \ge d^{-1/2}$, we have $\TC(q^\star) = \log \alpha + \frac{1}{2} \log(2\pi) - 1 + o(1)$.
\end{corollary}

To see what these bounds mean, take $p = 10^{-5}$. Crude Monte Carlo has the divergence $\log(1/p) \approx 11.5$, that is, about $10^5$ draws. By~\eqref{eq:halfspace-tc}, the product of the exact marginals of $q^\star$ has the divergence $\TC(q^\star) \in [1.46, 1.48]$, up to $\varepsilon(\mathbf{v})$, that is, a few draws. It thus removes about $87\%$ of the divergence, in any dimension and for any direction with small $v_\infty$. The upper bound in~\eqref{eq:halfspace-tc} has a simple interpretation: a direct computation gives $\KL\big( q^\star \,\|\, \mathcal{N}(\mu_\alpha \mathbf{v}, \mathbf{I}_d) \big) = \log(1/p) - \mu_\alpha^2/2$, and this Gaussian density, shifted to the mean of $q^\star$, is itself a product density. Proposition~\ref{prop:halfspace} thus agrees with the observation of \citet{au2003important} that shifted standard Gaussian densities, such as those centred at the most probable point of $A$, remain applicable in high dimension; the product of the exact marginals of $q^\star$ improves on this shifted density by at most $\sigma_\alpha^2/2 + \varepsilon(\mathbf{v})$. The dependence part grows like $\log \alpha$ only, that is, like $\frac{1}{2} \log \log (1/p)$: the rarity of such an event is mostly carried by small shifts of many marginals, and little by their dependence. These events are thus not hard to represent with~\eqref{eq:q}; they are harder to learn, as discussed in Section~\ref{sec:limitations}.

\paragraph{Consequences for Algorithm~\ref{alg:main}.} In the family~\eqref{eq:q}, the product of the exact marginals of $q^\star$ corresponds to $\kappa = 1$ and $\widetilde{q}_j = q^\star_j$. When the event is driven by many coordinates with comparable influence, the copula can remove at most $\TC(q^\star)$, which grows like $\log \alpha$ only: the held-out criterion of Section~\ref{sec:defence} can then select a copula weight close to $1$ at little cost, and the accuracy depends on the marginals.

\section{Numerical experiments}\label{sec:experiments}

\subsection{Protocol}\label{sec:protocol}

The method is implemented in \texttt{Python}, with the tree copulas fitted by \texttt{pyvinecopulib} \citep{pyvinecopulib}, with the weights $w_i$ as observation weights. Each method is run $100$ times independently on each example, and the proposed method always uses the constants of Table~\ref{tab:constants}, in particular $\delta = 1.5$. We report the relative bias $\overline{\widehat{p}}/p - 1$ of the mean $\overline{\widehat{p}}$ of the $100$ estimates, with its $95\%$ confidence interval; the empirical coefficient of variation $\mathrm{cv}$ of the estimates; the mean of the coefficients of variation~\eqref{eq:cvhat} estimated within each run; the coverage of the nominal $95\%$ confidence intervals $\widehat{p}\,(1 \pm 1.96\, \cvhat)$; and the mean number $N_G$ of evaluations of $G$. The variance reduction factor $\VRF = (\mathrm{cv}_{\mathrm{MC}}/\mathrm{cv})^2$, with $\mathrm{cv}_{\mathrm{MC}} = \sqrt{(1 - p)/(N_G\, p)}$, compares each method with crude Monte Carlo at the same cost. It is not reported for methods with a significant bias, and it is also given over the runs that stopped when some runs did not. The confidence intervals of the bias do not include the uncertainty of the reference values, given in Table~\ref{tab:settings}.

The method is compared with subset simulation and with iCE based on Gaussian mixtures (iCE-GM) and on von Mises--Fisher--Nakagami mixtures (iCE-vMFNM) \citep{papaioannou2019improved}. We use the reference \texttt{Python} codes of the Engineering Risk Analysis group of the Technical University of Munich \citep{eracodes}, as provided, apart from two changes required by recent versions of \texttt{numpy}. Subset simulation uses the adaptive conditional sampling algorithm of \citet{papaioannou2015mcmc} with conditional probability $p_0 = 0.1$, and its cost is counted as $N + (L - 1)(1 - p_0) N$ evaluations for $L$ levels of $N$ draws, leaving out the evaluations that do not contribute to the estimate. The iCE methods are run with at most $100$ iterations, with one mixture component ($K = 1$) and, when it differs, with a number of components adapted to the example. They use $\delta = 2.5$, the value of the reference codes, rather than the $\delta = 1.5$ of the proposed method. The comparison thus assesses complete methods, as available to a user, rather than auxiliary families alone. We did not include Gaussian variants designed for high dimension, such as that of \citet{elmasri2021improvement}, whose single Gaussian density cannot represent the several regions of $A$ of Section~\ref{sec:fourbranch} and of the Duffing oscillator, nor the neural nonparametric methods of Section~\ref{sec:intro}, whose architecture and training would have to be chosen for each example. The sample sizes are chosen so that the costs of the methods are close (Table~\ref{tab:settings}). The final estimate of the proposed method uses the $N + M$ draws from its final auxiliary density, whereas the iCE methods use the draws of their last iteration only; at the same cost, part of a difference in $\VRF$ thus comes from this allocation rather than from the auxiliary family. Where it matters, we therefore also compare $n\, \mathrm{cv}^2$, where $n$ is the number of draws from the final auxiliary density, which estimates $\chi^2(q^\star \,\|\, q)$ by~\eqref{eq:relvar}.

\begin{table}[tb]
\centering
\caption{The five examples and their settings: dimension $d$; reference value of $p$, obtained by crude Monte Carlo with the given number of draws (coefficient of variation in parentheses) or by quadrature; sample sizes $N$ and $M$ of Algorithm~\ref{alg:main}; number of draws per level of subset simulation (SuS) and of iCE; numbers of mixture components $K$ tested with iCE.}\label{tab:settings}
\vspace{4pt}
\footnotesize
\setlength{\tabcolsep}{4pt}
\begin{tabular}{@{}lrllcccc@{}}
\toprule
Example & $d$ & $p$ & reference & $N$, $M$ & SuS & iCE & $K$ \\
\midrule
four-branch function & $2$ & $2.2253 \times 10^{-3}$ & $2 \times 10^8$ draws ($0.15\%$) & $2000$, $2000$ & $3500$ & $3000$ & $1$, $4$ \\
heavy-tailed variables & $20$ & $1.0160 \times 10^{-4}$ & $2 \times 10^8$ draws ($0.70\%$) & $2000$, $2000$ & $3500$ & $3000$ & $1$ \\
Duffing oscillator & $100$ & $4.320 \times 10^{-4}$ & $10^8$ draws ($0.48\%$) & $5000$, $10\,000$ & $10\,000$ & $5000$ & $1$, $2$ \\
Darcy flow & $101$ & $7.71 \times 10^{-6}$ & $10^9$ draws ($1.14\%$) & $5000$, $10\,000$ & $7000$ & $10\,000$ & $1$ \\
credit portfolio & $251$ & $1.1065 \times 10^{-5}$ & quadrature (exact) & $5000$, $10\,000$ & $10\,000$ & $5000$ & $1$ \\
\bottomrule
\end{tabular}
\end{table}

\subsection{Four-branch function in dimension 2}\label{sec:fourbranch}

\begin{figure}[tb]
\centering
\includegraphics[width=\textwidth]{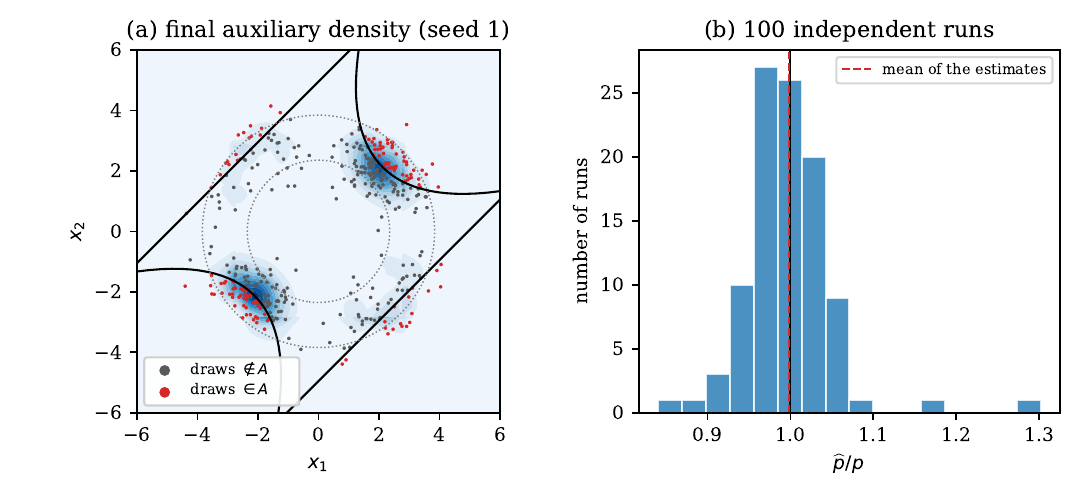}
\caption{Four-branch function. (a) Final auxiliary density of one run (shades of blue), boundary $\{G = 0\}$ of $A$ (black lines), contours of $f$ (dotted), and $400$ draws from the auxiliary density, in red when they fall in $A$. (b) Histogram of the ratios $\widehat{p}/p$ over $100$ independent runs.}\label{fig:fourbranch}
\end{figure}

The first example is a classical two-dimensional benchmark \citep{echard2011akmcs}: $\mathbf{X} \sim \mathcal{N}(\mathbf{0}, \mathbf{I}_2)$ and
\begin{equation}\label{eq:fourbranch}
G(x_1, x_2) = \min \left\{
\begin{array}{l}
3 + 0.1\,(x_1 - x_2)^2 - (x_1 + x_2)/\sqrt{2} \\
3 + 0.1\,(x_1 - x_2)^2 + (x_1 + x_2)/\sqrt{2} \\
(x_1 - x_2) + 7/\sqrt{2} \\
(x_2 - x_1) + 7/\sqrt{2}
\end{array}
\right\}.
\end{equation}
The set $A$ has four disjoint regions, so that $q^\star$ is multimodal, with a dependence structure that is not of Gaussian type (Figure~\ref{fig:fourbranch}a). The adapted number of mixture components is $K = 4$.

\begin{table}[tb]
\centering
\caption{Four-branch function ($p = 2.2253 \times 10^{-3}$, known to $\pm 0.3\%$ with $95\%$ confidence): results over $100$ independent runs. $N_G$: mean number of evaluations of $G$ (median in parentheses); ``not stopped'': runs that reached the maximal number of iterations; $\VRF$: variance reduction factor with respect to crude Monte Carlo at the same mean cost, over all the runs and, in parentheses, over the runs that stopped. The iCE codes do not return an estimate of the coefficient of variation.}\label{tab:fourbranch}
\vspace{4pt}
\footnotesize
\setlength{\tabcolsep}{4pt}
\begin{tabular}{@{}lccccccc@{}}
\toprule
Method & $N_G$ & not stopped & relative bias & cv & mean $\cvhat$ & coverage & $\VRF$ \\
\midrule
proposed method & $10\,000$ ($10\,000$) & $0$ & $-0.2\% \pm 1.1\%$ & $5.4\%$ & $4.3\%$ & $94\%$ & $15$ \\
subset simulation & $9800$ ($9800$) & $0$ & $-0.3\% \pm 2.0\%$ & $10.4\%$ & $7.8\%$ & $83\%$ & $4.2$ \\
iCE-GM, $K = 1$ & $32\,280$ ($9000$) & $8$ & $-0.7\% \pm 1.5\%$ & $7.9\%$ & -- & -- & $2.2$ ($7.5$) \\
iCE-GM, $K = 4$ & $49\,770$ ($9000$) & $14$ & $-1.1\% \pm 1.4\%$ & $7.4\%$ & -- & -- & $1.6$ ($8.7$) \\
iCE-vMFNM, $K = 1$ & $55\,560$ ($9000$) & $16$ & $0.0\% \pm 0.9\%$ & $4.4\%$ & -- & -- & $4.1$ ($24$) \\
iCE-vMFNM, $K = 4$\textsuperscript{a} & $66\,030$ ($9000$) & $19$ & $-0.1\% \pm 1.0\%$ & $4.8\%$ & -- & -- & $3.0$ ($20$) \\
crude Monte Carlo & $10\,000$ & -- & $0$ & $21.2\%$ & -- & -- & $1$ \\
\bottomrule
\end{tabular}

\smallskip
\raggedright\footnotesize \textsuperscript{a}Three further runs stopped with an error in the expectation--maximisation step of the code; the statistics are computed on the $97$ other runs.
\end{table}

The proposed method stops after four iterations in all the runs ($N_G = 10\,000$), without detectable bias, with a coefficient of variation of $5.4\%$ ($\VRF = 15$) and a coverage of $94\%$ (Table~\ref{tab:fourbranch} and Figure~\ref{fig:fourbranch}b). Subset simulation is also unbiased, but twice as variable. When they stop, the iCE methods need about $9000$ evaluations, and iCE-vMFNM is then more accurate ($\VRF$ of $20$ to $24$ over the runs that stopped); but $8$ to $19$ of their runs do not stop within $100$ iterations, which multiplies their mean cost by $3.6$ to $7.3$, even with $K = 4$. The estimated parameters agree with the structure of the example: both marginal weights are practically zero (below $10^{-9}$), and the small copula weight ($\kappa = 0.013$ on average) and bandwidth multiplier (median $0.59$) select a sharp non-Gaussian dependence, which concentrates the auxiliary density on the four regions of $A$ (Figure~\ref{fig:fourbranch}a).

\subsection{Two further examples}\label{sec:two-more}

Two examples of intermediate dimension are reported in Appendices~\ref{app:student} and~\ref{app:duffing}, with the same protocol. The first one is a linear event on $20$ dependent variables with Student marginals and a Gaussian copula, which is favourable to parametric mixtures: iCE-vMFNM is there the most accurate method, by a factor of three in variance, and the proposed method comes second, ahead of iCE-GM and of subset simulation. The second one is a Duffing oscillator in dimension $100$ driven by a random load, whose failure domain has two separated regions: the proposed method finds both in all the runs, whereas iCE-GM fails and iCE-vMFNM misses one of them in more than half of its runs; subset simulation is here the most efficient method. Both examples appear in Tables~\ref{tab:settings} and~\ref{tab:summary}, and their estimated marginal weights identify the coordinates that drive the event, the first ones of the Cholesky factor in the first example and the load terms close to the resonance in the second.

\subsection{Darcy flow in dimension 101}\label{sec:darcy}

The fourth example is the one-dimensional Darcy flow of \citet{uribe2020bayesian}, also studied by \citet{ehre2024stein} and \citet{beh2025affine}. The hydraulic head $u(y, \mathbf{x})$ on $y \in (0, 1)$ solves
\begin{equation}\label{eq:darcy}
\frac{\mathrm{d}}{\mathrm{d}y}\Big( a(y, \mathbf{x}) \frac{\mathrm{d}u}{\mathrm{d}y}(y, \mathbf{x}) \Big) = -s(y), \qquad a(0, \mathbf{x}) \frac{\mathrm{d}u}{\mathrm{d}y}(0, \mathbf{x}) = 2 - \sqrt{0.5}\, x_1, \qquad u(1, \mathbf{x}) = 1,
\end{equation}
with the source term $s(y) = 0.8 \sum_{i=1}^{4} \varphi\big((y - 0.2 i)/0.05\big)/0.05$. The log-conductivity is a Gaussian random field with mean $1$, variance $0.3$ and correlation function $\exp(-|y - y'|/0.1)$, represented by the first $100$ terms of its Karhunen--Lo\`eve expansion,
\begin{equation}\label{eq:darcy_kl}
\log a(y, \mathbf{x}) = 1 + \sqrt{0.3} \sum_{i=1}^{100} \sqrt{\theta_i}\, e_i(y)\, x_{i+1},
\end{equation}
where $(\theta_i, e_i)$ are the eigenpairs of the correlation function, sorted by decreasing eigenvalue \citep{ghanem1991stochastic}. The coordinate $x_1$ drives the inflow at $y = 0$, and $x_2, \dots, x_{101}$ the conductivity field, with a decreasing influence. The head is computed from $a\, \mathrm{d}u/\mathrm{d}y = 2 - \sqrt{0.5}\, x_1 - \int_0^y s$ by the trapezoidal rule on $500$ segments, and the event is that it exceeds $2.7$ somewhere in the domain:
\begin{equation}\label{eq:darcy_g}
G(\mathbf{x}) = 2.7 - \max_{y \in [0, 1]} u(y, \mathbf{x}).
\end{equation}
With the boundary condition imposed on the flux $a\, \mathrm{d}u/\mathrm{d}y$, rather than on $\mathrm{d}u/\mathrm{d}y$ as written by \citet{beh2025affine}, we recover their reference value, $7.78 \times 10^{-6}$, against $p = 7.71 \times 10^{-6}$ here. As in \citet{beh2025affine}, the iCE methods use $K = 1$.

\begin{table}[tb]
\centering
\caption{Darcy flow in dimension 101 ($p = 7.71 \times 10^{-6}$): results over $100$ independent runs; same notation as in Table~\ref{tab:fourbranch}. The reference value has itself a coefficient of variation of $1.14\%$ ($95\%$ interval $\pm 2.2\%$), which is not included in the confidence intervals of the bias.}\label{tab:darcy}
\vspace{4pt}
\footnotesize
\setlength{\tabcolsep}{4pt}
\begin{tabular}{@{}lccccccc@{}}
\toprule
Method & $N_G$ & not stopped & relative bias & cv & mean $\cvhat$ & coverage & $\VRF$ \\
\midrule
proposed method & $40\,000$ ($40\,000$) & $0$ & $+0.9\% \pm 0.6\%$ & $2.8\%$ & $2.4\%$ & $93\%$ & $4200$ \\
subset simulation & $38\,310$ ($38\,500$) & $0$ & $+2.8\% \pm 2.6\%$ & $13.2\%$ & $8.0\%$ & $79\%$ & $196$ \\
iCE-GM, $K = 1$\textsuperscript{a} & $345\,840$ ($50\,000$) & $24$ & $-100\%$ & -- & -- & -- & -- \\
iCE-vMFNM, $K = 1$ & $40\,000$ ($40\,000$) & $0$ & $+1.1\% \pm 0.8\%$ & $4.1\%$ & -- & -- & $1900$ \\
crude Monte Carlo & $40\,000$ & -- & $0$ & $180\%$ & -- & -- & $1$ \\
\bottomrule
\end{tabular}

\smallskip
\raggedright\footnotesize \textsuperscript{a}$23$ runs stopped with a numerical error in the code; the other $77$ estimates are all smaller than $p$ by at least eight orders of magnitude; $N_G$ and the number of runs not stopped are computed on these $77$ runs.
\end{table}

\begin{figure}[tb]
\centering
\includegraphics[width=\textwidth]{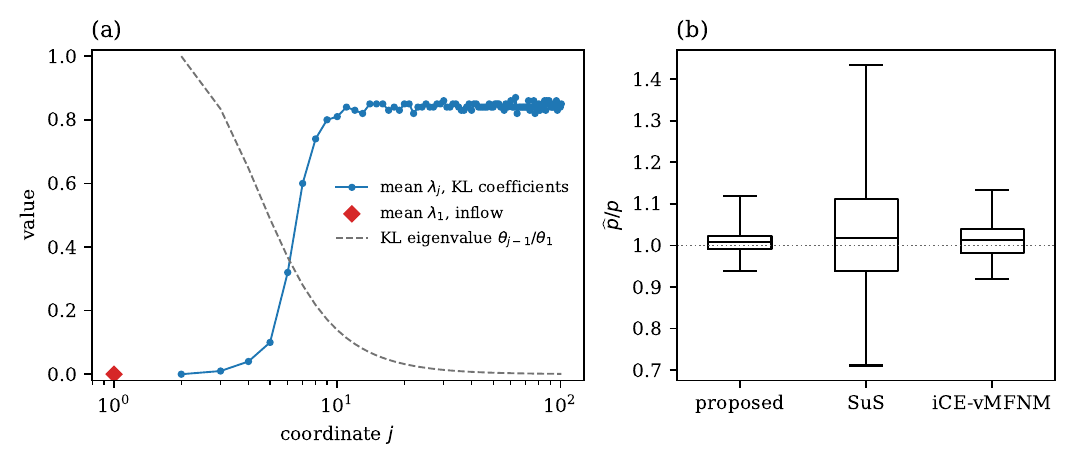}
\caption{Darcy flow in dimension 101. (a) Mean over $100$ runs of the estimated marginal weights $\lambda_j$ of the final auxiliary density, for the inflow coordinate $x_1$ and the Karhunen--Lo\`eve coefficients $x_j$, $j \ge 2$; dashed line: normalised eigenvalue $\theta_{j-1}/\theta_1$ of the term that multiplies $x_j$. (b) Ratios $\widehat{p}/p$ over $100$ independent runs (boxes: quartiles; whiskers: extreme values). iCE-GM is not shown.}\label{fig:darcy}
\end{figure}

The proposed method stops after six iterations in all the runs ($N_G = 40\,000$), with a coefficient of variation of $2.8\%$ ($\VRF \approx 4200$), estimates between $0.94$ and $1.12$ times $p$, and a coverage of $93\%$ (Table~\ref{tab:darcy} and Figure~\ref{fig:darcy}b). Its mean is $0.9\%$ above the reference value, within the uncertainty of the latter, as is that of iCE-vMFNM ($+1.1\%$). iCE-vMFNM performs well in this example ($\mathrm{cv} = 4.1\%$ at the same cost), with a variance $2.2$ times larger, partly because the proposed method devotes more draws to its final auxiliary density ($N + M = 15\,000$, against $10\,000$): per such draw, $n\, \mathrm{cv}^2$ is $11.8$ against $16.8$, a ratio of $1.4$. Subset simulation is about five times more variable ($\mathrm{cv} = 13.2\%$, coverage $79\%$), and iCE-GM fails. \citet{beh2025affine} report normalised root-mean-square errors of $0.167$ for iCE-vMFNM and $0.078$ for their gradient-based ALDI-IS method, with $13\,320$ and $13\,205$ evaluations, against $0.029$ with $40\,000$ evaluations for the proposed method. These budgets differ, and the squared error of an adaptive scheme does not decrease as $1/N_G$, since a larger budget also improves the fitted auxiliary density: here iCE-vMFNM reaches $\mathrm{nRMSE} \approx 0.042$ with $40\,000$ evaluations, against $0.167$ with $13\,320$, which divides $\mathrm{nRMSE}^2 \times N_G$ by five. These three values are therefore indicative only, and a comparison at equal budget would be needed to rank the methods. The marginal weights follow the structure of the example (Figure~\ref{fig:darcy}a): the weight of the inflow coordinate is practically zero, and those of the Karhunen--Lo\`eve coefficients increase with their index, below $0.5$ for the first five and much larger beyond the tenth, so that $6.9$ coordinates are learned on average, in agreement with the decrease of the eigenvalues. The copula weight is small ($\kappa = 0.007$ on average), but the learned dependence is itself strongly smoothed: with a median bandwidth multiplier of $28.4$, each pair copula is already shrunk towards the independence copula, so that the defence of the mixture adds little to that of the smoothing.

\subsection{Credit portfolio in dimension 251}\label{sec:portfolio}

The last example is a large-loss probability of a credit portfolio, a classical testbed of rare event simulation \citep{glasserman2005importance,chan2010efficient}, in the model of \citet{chiron2023failure} with a higher threshold. The losses $\mathbf{Z} \in \R^{250}$ follow a multivariate Student distribution with $\nu = 4$ degrees of freedom and dispersion matrix $\mathbf{D}$, with diagonal entries $9 - 8\rho^2$ and off-diagonal entries $\rho^2$, $\rho = 0.25$, and the event is that at least $125$ of them exceed $0.5\sqrt{250}$:
\begin{equation}\label{eq:portfolio}
G(\mathbf{x}) = 124.5 - \#\big\{ i \in \{1, \dots, 250\} : Z_i > 0.5\sqrt{250} \big\}.
\end{equation}
We use the representation
\begin{equation}\label{eq:portfolio_std}
\mathbf{Z} = \frac{\mathbf{L}\, (X_1, \dots, X_{250})^\top}{\sqrt{W/\nu}}, \qquad W = F_{\chi^2_\nu}^{-1}\big(\Phi(X_{251})\big),
\end{equation}
where $\mathbf{L}$ is the lower Cholesky factor of $\mathbf{D}$ and $\mathbf{X} \sim \mathcal{N}(\mathbf{0}, \mathbf{I}_{251})$. Small values of $X_{251}$ inflate all the losses at once: this common shock is the main route to the event. Given $W$ and the common Gaussian factor of $\mathbf{D}$, the number of exceedances is binomial, so that $p = 1.1065 \times 10^{-5}$ is computed by quadrature. The function $G$ is piecewise constant, and the set $A$ is connected, so that $K = 1$ is the adapted number of components.

\begin{table}[tb]
\centering
\caption{Credit portfolio in dimension 251 ($p = 1.1065 \times 10^{-5}$, exact): results over $100$ independent runs; same notation as in Table~\ref{tab:fourbranch}.}\label{tab:portfolio}
\vspace{4pt}
\footnotesize
\setlength{\tabcolsep}{4pt}
\begin{tabular}{@{}lccccccc@{}}
\toprule
Method & $N_G$ & not stopped & relative bias & cv & mean $\cvhat$ & coverage & $\VRF$ \\
\midrule
proposed method & $45\,000$ ($45\,000$) & $0$ & $+1.5\% \pm 1.6\%$ & $7.8\%$ & $4.8\%$ & $89\%$ & $330$ \\
subset simulation & $53\,380$ ($55\,000$) & $0$ & $-23.1\% \pm 2.5\%$ & $16.5\%$ & $6.5\%$ & $17\%$ & --\textsuperscript{a} \\
iCE-GM, $K = 1$\textsuperscript{b} & -- & -- & $-100\%$ & -- & -- & -- & -- \\
iCE-vMFNM, $K = 1$ & $450\,050$ ($500\,000$) & $89$ & $-58.7\% \pm 10.3\%$ & $127\%$ & -- & -- & --\textsuperscript{a} \\
crude Monte Carlo & $45\,000$ & -- & $0$ & $142\%$ & -- & -- & $1$ \\
\bottomrule
\end{tabular}

\smallskip
\raggedright\footnotesize \textsuperscript{a}Not reported: the estimator is biased, and its variance alone does not measure its accuracy.\\
\textsuperscript{b}$96$ runs stopped with a numerical error in the code; the other $4$ estimates are smaller than $10^{-280}$.
\end{table}

\begin{figure}[tb]
\centering
\includegraphics[width=\textwidth]{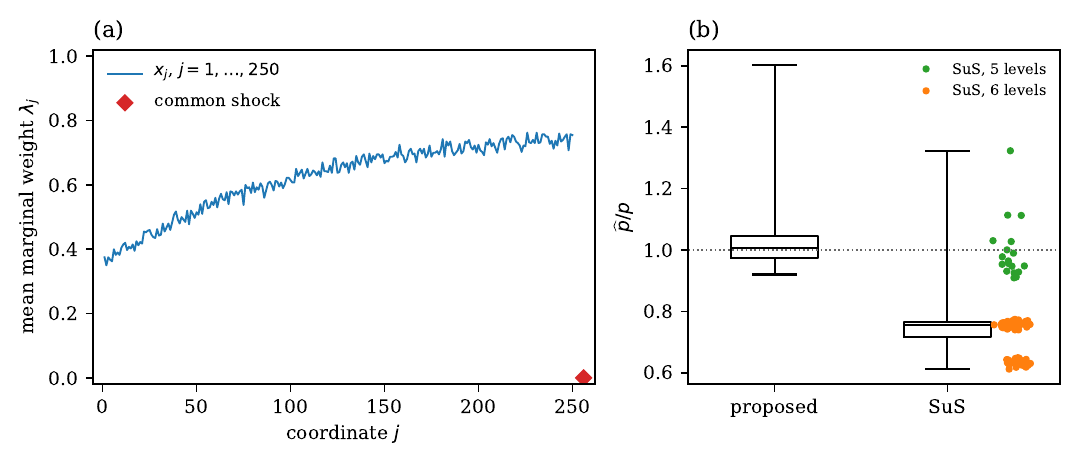}
\caption{Credit portfolio in dimension 251. (a) Mean over $100$ runs of the estimated marginal weights $\lambda_j$ of the final auxiliary density, for the coordinates $x_1, \dots, x_{250}$ and the common-shock coordinate $x_{251}$. (b) Ratios $\widehat{p}/p$ over $100$ independent runs (boxes: quartiles; whiskers: extreme values); the points show the subset simulation runs according to their number of levels. The iCE methods are not shown.}\label{fig:portfolio}
\end{figure}

The proposed method stops after seven iterations in all the runs ($N_G = 45\,000$), without significant bias with respect to the exact value, with a coefficient of variation of $7.8\%$ ($\VRF = 330$), estimates between $0.92$ and $1.60$ times $p$, and a coverage of $89\%$ (Table~\ref{tab:portfolio}). The reference implementation of subset simulation underestimates $p$ by $23\%$ on average. It sets each intermediate threshold to the empirical $p_0$-quantile of $G$ and each conditional probability to $p_0$, whereas, since $G$ takes integer values, more than a fraction $p_0$ of the draws lie below the threshold. Accordingly, the $18$ runs with five levels are close to unbiased, whereas the $82$ runs with six levels gather around $0.63$ and $0.76$ times $p$ (Figure~\ref{fig:portfolio}b). The bias would disappear with the actual fraction of draws below each threshold, or with the equivalent continuous function $0.5\sqrt{250} - Z_{(125)}$, where $Z_{(125)}$ is the $125$-th largest loss. We kept the reference implementation and the same function $G$ for all the methods, so that this bias is an artefact of the implementation on a piecewise-constant function, not of subset simulation itself; the iCE scheme is not affected, since it works with $\Phi(-G/\sigma)$. Both parametric iCE methods fail in dimension $251$. The marginal weight of the common shock $x_{251}$ is practically zero (below $10^{-3}$), and $69$ of the other $250$ coordinates are learned on average, with weights that increase with $j$, from $0.38$ on average for the first ten to $0.74$ for the last ten, because $\mathbf{L}$ is lower triangular. As in the example of Appendix~\ref{app:student}, this ranking reflects the factorisation, since the losses are exchangeable: with $\mathbf{L}$, the common Gaussian factor of the losses is spread over the first coordinates, whereas a spectral factorisation of $\mathbf{D}$ would put it on a single coordinate, along $(1, \dots, 1)/\sqrt{250}$, as the Karhunen--Lo\`eve expansion does in Section~\ref{sec:darcy}, and would probably reduce the number of learned coordinates. The copula weight is close to $1$ ($0.94$ on average, median bandwidth multiplier $64$): the auxiliary density is nearly a product of its learned marginals, which keeps the fit tractable in dimension $251$.

\subsection{Summary and relation to the analysis}\label{sec:summary}

Table~\ref{tab:summary} gathers the results. With the same constants in all the examples, the proposed method stopped in all the $500$ runs, after four to seven iterations, without significant bias, with coefficients of variation between $2.8\%$ and $7.8\%$, except for the Duffing oscillator, and with coverages between $89\%$ and $96\%$. It was more accurate than subset simulation in four of the five examples, and less accurate for the Duffing oscillator. iCE-vMFNM was the most accurate method when its family suited the problem, for the heavy-tailed variables, and second for the Darcy flow; in the other examples, the parametric mixtures did not stop, missed a region of $A$, or failed, in particular the Gaussian mixtures, whose full covariance matrices are not regularised, in dimension $100$ and more. The estimated parameters of the proposed method adapted to each example: the marginal weights identified the coordinates that drive the event, and the copula weight and bandwidth multiplier selected a sharp dependence for the four-branch function and nearly independent auxiliary densities for the heavy-tailed variables and the credit portfolio. The marginal weights are not sensitivity indices in a formal sense, and their ranking depends on the representation $\mathbf{Z} = T(\mathbf{X})$. The main benefit of the method is thus its robustness: it is not the most efficient method in every example, but it stopped without significant bias in all of them, with the same constants.

\begin{table}[!b]
\centering
\caption{Summary of the five examples: variance reduction factor $\VRF$ with respect to crude Monte Carlo at the same mean cost, over all the runs and, in brackets, over the runs that stopped when some did not; in parentheses, coverage of the nominal $95\%$ confidence intervals, for the methods that estimate their coefficient of variation. For iCE, when two numbers of components were tested, the better one is given (Tables~\ref{tab:fourbranch}--\ref{tab:portfolio}, \ref{tab:student} and~\ref{tab:duffing}). ``Fails'': numerical errors or estimates wrong by orders of magnitude in most runs. ``Biased'': significant bias, so that the $\VRF$ is not reported over all the runs (Section~\ref{sec:protocol}).}\label{tab:summary}
\vspace{4pt}
\footnotesize
\setlength{\tabcolsep}{4pt}
\begin{tabular}{@{}lrlcccc@{}}
\toprule
Example & $d$ & $p$ & proposed method & subset simulation & iCE-GM & iCE-vMFNM \\
\midrule
four-branch function & $2$ & $2.2 \times 10^{-3}$ & $15$ ($94\%$) & $4.2$ ($83\%$) & $2.2$ [$7.5$] & $4.1$ [$24$] \\
heavy-tailed variables & $20$ & $1.0 \times 10^{-4}$ & $152$ ($96\%$) & $24$ ($73\%$) & $54$ & $442$ \\
Duffing oscillator & $100$ & $4.3 \times 10^{-4}$ & $2.1$ ($91\%$) & $8.5$ ($78\%$) & fails & biased [$93$]\textsuperscript{a} \\
Darcy flow & $101$ & $7.7 \times 10^{-6}$ & $4200$ ($93\%$) & $196$ ($79\%$) & fails & $1900$ \\
credit portfolio & $251$ & $1.1 \times 10^{-5}$ & $330$ ($89\%$) & biased ($17\%$)\textsuperscript{b} & fails & biased \\
\bottomrule
\end{tabular}

\smallskip
\raggedright\footnotesize \textsuperscript{a}The lower region of $A$ is missed in $57$ runs out of $100$.
\textsuperscript{b}Relative bias $-23\%$, due to the piecewise-constant function $G$ (Section~\ref{sec:portfolio}).
\end{table}

\paragraph{Estimated coefficients of variation.} The mean of the coefficients of variation estimated within the runs is below the empirical coefficient of variation in all the examples, by $10\%$ to $40\%$, and by half for the Duffing oscillator. Part of this gap is expected without any bias. Given the final auxiliary density, the estimate~\eqref{eq:cvhat} is unbiased, at least on its $M$ new points, so that its variance over the runs is the mean of its conditional variances; the mean of $\cvhat$ averages their square roots instead, which gives a smaller value when the conditional variance varies from run to run, as it does for the Duffing oscillator. With skewed importance weights, the empirical variance within a run is also usually below the true variance, although it is unbiased. The stopping rule may add to this gap (Section~\ref{sec:algorithm}). The coverages, between $89\%$ and $96\%$, show that $\cvhat$ nevertheless remains a usable indicator of accuracy.

\paragraph{Relation to Section~\ref{sec:theory}.} In these examples, the event depends, at least weakly, on almost all the coordinates; only $x_{51}$ in the Duffing oscillator is exactly inactive in the sense of~\hypref{H:inactive}. The Darcy flow is a typical instance of Section~\ref{sec:theory-certified}. By~\eqref{eq:darcy_kl}, $\partial G/\partial x_{i+1} = \sqrt{0.3\, \theta_i}\, \langle DG, e_i \rangle$ where $G$ is differentiable, with $DG$ the derivative of $G$ with respect to the log-conductivity field in $L^2(0,1)$, and since the eigenfunctions $e_i$ are orthonormal, $\sum_{i > i_0} (\partial G/\partial x_{i+1})^2 \le 0.3\, \theta_{i_0+1}\, \|DG\|^2$ for any $i_0$. The sensitivities of the coefficients beyond the first ones are thus controlled by the eigenvalues, in agreement with the marginal weights of Figure~\ref{fig:darcy}a. The Duffing oscillator is of the same type, the load terms close to the resonance playing the role of the first coefficients. In the credit portfolio, once the common shock is learned, the event depends on many coordinates with a small influence, as in Section~\ref{sec:theory-halfspace}, and the selected copula weights close to $1$ agree with~\eqref{eq:split-kappa}. Finally, the factor $1/\kappa$ of Corollary~\ref{cor:inactive} without~\hypref{H:copula} is far from sharp: for the Darcy flow, $1/\kappa \approx 140$, whereas the coefficient of variation of $2.8\%$ obtained with $n = N + M = 15\,000$ draws corresponds, by~\eqref{eq:relvar}, to $1 + \chi^2(q^\star \,\|\, q) \approx 13$. Remark~\ref{rem:tree} explains part of this gap: the tree couples each coordinate to a single parent, and the bound~\eqref{eq:tree-bound} has no factor $1/\kappa$.

\section{Discussion}\label{sec:discussion}

\subsection{Limitations}\label{sec:limitations}

\paragraph{Independent coordinates.} The method requires independent coordinates: if $f$ has a copula of its own, the mixture with the independence copula no longer controls the importance weights. The problem must therefore be written in terms of a standard Gaussian vector, $\mathbf{Z} = T(\mathbf{X})$, as in all our examples. The method works best when this representation aligns the event with a few coordinates, as the Karhunen--Lo\`eve expansion of Section~\ref{sec:darcy} does.

\paragraph{Events driven by many coordinates.} If the event depends on many coordinates with comparable weights, for instance $A = \{\sum_{j=1}^{d_0} x_j \ge \alpha \sqrt{d_0}\}$ with a large $d_0$, each marginal of $q^\star$ departs from $f_j$ by $O(d_0^{-1/2})$ only. The product of these marginals remains close to $q^\star$ (Section~\ref{sec:theory-halfspace}), but each departure reduces the divergence by $O(1/d_0)$ only, so that the held-out criterion cannot select them unless the sample size grows with $d_0$. Parametric families such as von Mises--Fisher--Nakagami mixtures, or Gaussian densities on a few directions \citep{uribe2021cross}, are better suited to such events.

\paragraph{Bounds that are not uniform in the dimension.} The bound~\eqref{eq:bound} grows with the number of learned coordinates and with $1/\kappa$, and the sum in~\hypref{H:marginals} grows with the number of inactive coordinates whose weight stays below $1$ (Section~\ref{sec:theory-inactive}). In the experiments, the importance weights did not degenerate, even with about $70$ learned coordinates in the credit portfolio, but occasional large overestimates occurred; their large estimated coefficient of variation would call in practice for additional draws. A bound uniform in the dimension requires that only a bounded number of marginals depart from those of $f$, or a global defensive component $\lambda_0 f + (1 - \lambda_0) q$, which we did not need.

\paragraph{Computational cost.} In dimension $100$ and more, a run took about $40$ minutes on a laptop computer, mostly spent fitting the auxiliary densities, against a few seconds to a minute for iCE-vMFNM and $8$ to $15$ minutes for subset simulation. This overhead is comparable to $40\,000$ evaluations of a function that takes $60$ ms, and becomes negligible for the expensive functions that motivate rare event simulation; fitting the marginals and pair copulas in parallel would reduce it. Finally, the copula is restricted to the first tree of a vine, which was sufficient in our examples, but may not be for more complex dependence structures.

\subsection{Conclusion}\label{sec:conclusion}

We have proposed a nonparametric adaptive importance sampling method for rare events that remains efficient in dimension several hundred. Its auxiliary density combines generalized Pareto--kernel--generalized Pareto marginals and a tree of nonparametric pair copulas, with defensive weights on each marginal and on the copula, all estimated by held-out cross-entropy, so that the user only sets the sample sizes. The analysis of Section~\ref{sec:theory} explains why this family suits high dimension; it bears on a given density of the family, and the analysis of the learning step remains open. Coordinates that do not influence the event, and that the copula does not couple to the others, only add one-dimensional terms to the divergences that govern the accuracy of the estimator. When the event is a half-space driven by many coordinates, its rarity is mostly carried by the marginals. In five examples in dimension $2$ to $251$, the method stopped in every run, without significant bias, gave fairly reliable estimates of its own accuracy, and identified the coordinates that drive the event. Its main benefit is robustness: it did not fail where parametric mixtures did, and it was usually, but not always, more accurate than subset simulation, while a well-suited parametric family remains more efficient when $q^\star$ is unimodal.

Several extensions are natural: vines with more than one tree, selected by the same held-out criterion; a formal link between the marginal weights and sensitivity measures for rare events; an analysis of the learned auxiliary density, and in particular of the estimated weights; and a combination with surrogate models of $G$.

\section*{Code and data availability}

The paper uses no external data. The implementation of the method, the scripts of the five
examples and the results of all the runs reported in the paper are available at
\begin{center}
\url{https://github.com/jmorio44/high-dimensional-defensive-nais}
\end{center}

\section*{Disclosure statement}

The authors report that there are no competing interests to declare.

\bibliography{references}

\appendix

\section{Proofs}\label{app:proofs}

This appendix contains the proofs of Lemma~\ref{lem:criteria} and of the results of Section~\ref{sec:theory}.

\subsection{Proof of Lemma~\ref{lem:criteria}}

The first part of item~(i) is \citet[Theorem~1]{beh2026consistency}, which applies since $q > 0$ wherever $q^\star > 0$, as required in~\eqref{eq:is}, and since convergence in distribution to a constant is convergence in probability. The second part is \citet[Lemma~3]{beh2026consistency}: when $\sup_d \KL(q^\star \,\|\, q) < \infty$, Markov's inequality applied to $\log^+ (q^\star/q)(\mathbf{Y})$, whose expectation is at most $\KL(q^\star \,\|\, q) + 1$ as in the proof of Lemma~\ref{lem:target}, shows that the log-ratio is bounded in probability, so that $(q^\star/q)(\mathbf{Y})/n \to 0$ in probability for any $n \to \infty$. Item~(iv) is \citet[Remark~3.3]{beh2025insight}. For~(ii), we have
\[
  \frac{\widehat{p}}{p} - 1 = \frac{1}{n} \sum_{i=1}^n Z_i,
\]
where the $Z_i = q^\star(\mathbf{X}_i)/q(\mathbf{X}_i) - 1$ are independent copies of $Z$, with mean $0$ and variance $\int (q^\star)^2/q - 1 = \chi^2(q^\star \,\|\, q)$. For~(iii), we prove a stronger statement. Assume that $0 < \chi^2(q^\star \,\|\, q) < \infty$ and that, for any $\varepsilon > 0$,
\begin{equation}\label{eq:lindeberg}
  \frac{1}{\chi^2(q^\star \,\|\, q)}\, \E\left[ Z^2\, \ind\left( |Z| > \varepsilon \sqrt{n\, \chi^2(q^\star \,\|\, q)} \right) \right] \longrightarrow 0.
\end{equation}
The normalised error
\[
  \sqrt{\frac{n}{\chi^2(q^\star \,\|\, q)}} \left( \frac{\widehat{p}}{p} - 1 \right)
  = \sum_{i=1}^n \frac{Z_i}{\sqrt{n\, \chi^2(q^\star \,\|\, q)}}
\]
is a triangular array of independent, centred variables whose variances sum to $1$, and~\eqref{eq:lindeberg} is its Lindeberg condition, so that it converges in distribution to $\mathcal{N}(0,1)$ by the Lindeberg--Feller theorem \citep[Theorem~27.2]{billingsley1995}. For any $t > 0$,
\[
  \E\big[ Z^2\, \ind(|Z| > t) \big] \le t^{-\beta}\, \E|Z|^{2+\beta}.
\]
With $t = \varepsilon \sqrt{n\, \chi^2(q^\star \,\|\, q)}$, the condition~\eqref{eq:lindeberg} thus holds as soon as
\[
  \E|Z|^{2+\beta} = o\left( n^{\beta/2}\, \chi^2(q^\star \,\|\, q)^{1 + \beta/2} \right),
\]
and in particular under the assumptions of~(iii).

\subsection{Proof of Lemma~\ref{lem:decomposition}}

By~\eqref{eq:q}, we have, for any $\mathbf{x}$,
\[
  \log \frac{h(\mathbf{x})}{q(\mathbf{x})} = \log \frac{h(\mathbf{x})}{\prod_{j=1}^d h_j(x_j)} + \sum_{j=1}^d \log \frac{h_j(x_j)}{\widetilde{q}_j(x_j)} - \log\Big[ (1 - \kappa)\, c_{\mathcal{T}}\big( \widetilde{Q}_1(x_1), \dots, \widetilde{Q}_d(x_d) \big) + \kappa \Big],
\]
and integrating against $h$ gives~\eqref{eq:split-general}. With $\kappa = 1$, the last term vanishes and $q = q_\perp$, which gives~\eqref{eq:split-qperp} for $h = q^\star$. The density $f$ is of the form~\eqref{eq:q}, with $\lambda_j = 1$ for any $j$ and $\kappa = 1$, which gives the second equality in~\eqref{eq:split-p}; the first one holds since $q^\star/f = \ind_A/p$ is equal to $1/p$ on the support of $q^\star$. The first bound in~\eqref{eq:split-kappa} and the bound~\eqref{eq:split-lambda} follow from the convexity of $g \mapsto \KL(h \,\|\, g)$, and the second bound in~\eqref{eq:split-kappa} follows from $q \ge \kappa\, q_\perp$.

\subsection{Proofs of Proposition~\ref{prop:inactive}, Corollary~\ref{cor:inactive} and Remark~\ref{rem:tree}}

Under~\hypref{H:copula}, the vectors $\mathbf{X}_{i,J}$ and $(X_{ij})_{j \in J^c}$ are independent, with densities $q_J$ and $\prod_{j \in J^c} \widetilde{q}_j$. Under~\hypref{H:inactive}, we have $\ind_A(\mathbf{x}) = \ind_{A_J}(\mathbf{x}_J)$, so that
\[
  \frac{q^\star}{q}(\mathbf{x}) = \frac{\ind_A f}{p\, q}(\mathbf{x})
  = \frac{q^\star_J}{q_J}(\mathbf{x}_J) \prod_{j \in J^c} \frac{f_j(x_j)}{\widetilde{q}_j(x_j)},
\]
which gives the representation of $\widehat{p}/p$, and $\E[R_i] = \prod_{j \in J^c} \int f_j = 1$. If $\lambda_j = 1$ for any $j \in J^c$, then $\widetilde{q}_j = f_j$ and $R_i = 1$, which gives~(i). The identities of~(ii) follow from $1 + \chi^2(h \,\|\, g) = \int h^2/g$ and from the factorisations of $q$, $q^\star$ and $f$. Item~(iii) follows from the joint convexity of $\chi^2$ and $\KL$, applied to $\widetilde{q}_j = \lambda_j f_j + (1 - \lambda_j) \widehat{g}_j$, and from $f_j/\widetilde{q}_j \le 1/\lambda_j$, which gives
\[
  \int \frac{f_j^2}{\widetilde{q}_j} \le \frac{1}{\lambda_j}, \qquad
  \int f_j \log \frac{f_j}{\widetilde{q}_j} \le \log \frac{1}{\lambda_j}.
\]
For~(iv), the bound $q \ge \kappa\, q_\perp$ gives
\[
  \log \frac{h}{q} \le \log \frac{h}{q_\perp} + \log \frac{1}{\kappa}, \qquad
  \int \frac{h^2}{q} \le \frac{1}{\kappa} \int \frac{h^2}{q_\perp};
\]
since $q_\perp$ is of the form~\eqref{eq:q} with $\kappa = 1$, it satisfies~\hypref{H:copula}, and~(ii) applies to it with $q_{\perp,J}$ in place of $q_J$.

For Corollary~\ref{cor:inactive}, we have, for any $y_j \ge 0$,
\[
  \prod_{j \in J^c} (1 + y_j) \le \exp \sum_{j \in J^c} y_j ,
\]
so that, by~(ii), or by~(iv) without~\hypref{H:copula}, and by~\hypref{H:marginals}, the divergences $\chi^2(q^\star \,\|\, q)$ and $\chi^2(f \,\|\, q)$ are bounded in $d$. Lemma~\ref{lem:criteria}(ii) then gives the bound $C/n$ on the relative variance, hence the consistency of $\widehat{p}$ by Chebyshev's inequality, and Lemma~\ref{lem:criteria}(iv) gives the non-degeneracy of the weights.

For Remark~\ref{rem:tree}, the edges of $\mathcal{T}$ that are not in $\mathcal{T}_J$ are the pairs $\{j, \mathrm{pa}(j)\}$, $j \in J^c$, so that $c_{\mathcal{T}}(\mathbf{u}) = c_{\mathcal{T}_J}(\mathbf{u}_J) \prod_{j \in J^c} c_{j\, \mathrm{pa}(j)}(u_j, u_{\mathrm{pa}(j)})$, with $c_{\mathcal{T}_J}$ the product of the pair copulas of $\mathcal{T}_J$, and
\[
  q_{\mathcal{T}}(\mathbf{x}) = q_{\mathcal{T}, J}(\mathbf{x}_J) \prod_{j \in J^c} q_{j \mid \mathrm{pa}(j)}(x_j \mid x_{\mathrm{pa}(j)}),
  \qquad q_{\mathcal{T}, J} = c_{\mathcal{T}_J}(\widetilde{Q}_J)\, q_{\perp, J}.
\]
Since the pair copulas have uniform margins, each conditional density integrates to $1$ in $x_j$, and integrating out the coordinates of $J^c$ from the leaves of $\mathcal{T}$ shows that $q_{\mathcal{T},J}$ is the marginal of $q_{\mathcal{T}}$ on $J$. Under~\hypref{H:inactive}, $q^\star = q^\star_J \otimes \prod_{j \in J^c} f_j$, so that, for $j \in J^c$, $Y_j$ has density $f_j$ and is independent of $Y_{\mathrm{pa}(j)}$, and integrating $\log(q^\star/q_{\mathcal{T}})$ against $q^\star$ gives
\[
  \KL(q^\star \,\|\, q_{\mathcal{T}}) = \KL(q^\star_J \,\|\, q_{\mathcal{T}, J}) + \sum_{j \in J^c} \E\, \KL\big( f_j \,\big\|\, q_{j \mid \mathrm{pa}(j)}(\cdot \mid Y_{\mathrm{pa}(j)}) \big).
\]
By~(ii) applied to $q_\perp$, which satisfies~\hypref{H:copula}, $\KL(q^\star \,\|\, q_\perp) = \KL(q^\star_J \,\|\, q_{\perp,J}) + \sum_{j \in J^c} \KL(f_j \,\|\, \widetilde{q}_j)$, and~\eqref{eq:tree-bound} follows from the convexity of $\KL$ in its second argument, since $q = (1 - \kappa)\, q_{\mathcal{T}} + \kappa\, q_\perp$.

\subsection{Proof of Lemma~\ref{lem:target}}

On $A$, we have $G \le 0$, hence $\Phi(-G/\sigma) \ge 1/2$ and $r \in [1, 2]$, while $r = 0$ outside $A$. In particular $r^2 \ge r$, so that $\E_{\pi_\sigma}(r^2) \ge \E_{\pi_\sigma}(r) = p/p_\sigma$, and~\eqref{eq:stop} gives
\[
  \frac{p_\sigma}{p} = \frac{\E_{\pi_\sigma}(r)}{\E_{\pi_\sigma}(r)^2} \le \frac{\E_{\pi_\sigma}(r^2)}{\E_{\pi_\sigma}(r)^2} \le 1 + \delta^2 .
\]
We obtain $q^\star/\pi_\sigma = (p_\sigma/p)\, r \le 2 p_\sigma / p = C \le 2(1 + \delta^2)$.

We now write
\[
  \KL(q^\star \,\|\, q) = \E_{q^\star} \log \frac{q^\star}{\pi_\sigma} + \E_{q^\star} \log \frac{\pi_\sigma}{q}.
\]
The first term is at most $\log C$, and the second one is at most
\[
  \E_{q^\star} \log^+ \frac{\pi_\sigma}{q} \le C\, \E_{\pi_\sigma} \log^+ \frac{\pi_\sigma}{q},
\]
with
\[
  \E_{\pi_\sigma} \log^+ \frac{\pi_\sigma}{q} = \KL(\pi_\sigma \,\|\, q) + \E_{\pi_\sigma} \log^+ \frac{q}{\pi_\sigma}
  \le \KL(\pi_\sigma \,\|\, q) + 1,
\]
since
\[
  \E_{\pi_\sigma} \log^+ \frac{q}{\pi_\sigma} \le \E_{\pi_\sigma} \left( \frac{q}{\pi_\sigma} - 1 \right)^+ \le \int q = 1,
\]
as in \citet[Lemma~2]{beh2026consistency}.

\subsection{Proofs of Proposition~\ref{prop:certified} and Corollary~\ref{cor:certified}}

The identity~\eqref{eq:certified-identity} follows by integrating against $\pi_\sigma$ the decomposition
\[
  \log \frac{\pi_\sigma}{q} = \log \frac{\pi_{\sigma,J}}{q_J} + \log \frac{\pi_\sigma}{\pi_{\sigma,J} \otimes f_{J^c}}
  + \sum_{j \in J^c} \log \frac{f_j}{\widetilde{q}_j},
\]
since
\[
  \E_{\pi_\sigma} \log \frac{f_j}{\widetilde{q}_j} = \KL(\pi_{\sigma,j} \,\|\, \widetilde{q}_j) - \KL(\pi_{\sigma,j} \,\|\, f_j).
\]
Let $\Pi_J$ be the coordinate projector on the coordinates in $J$, and let
\[
  H_\sigma = \E_{\pi_\sigma}\left[ \nabla \log \Phi\left( -\frac{G}{\sigma} \right) \nabla \log \Phi\left( -\frac{G}{\sigma} \right)^{\!\top} \right],
\]
whose diagonal entries are the indices $\zeta_j$. The density proportional to $\E_f\big( \Phi(-G/\sigma) \mid \Pi_J \mathbf{X} \big) f$ is $\pi_{\sigma,J} \otimes f_{J^c}$, so that \citet[Corollary~2.11]{zahm2022}, applied with the standard Gaussian prior, for which their constants are equal to $1$, the function $\Phi(-G/\sigma)$ and the projector $\Pi_J$, gives
\[
  \KL\big( \pi_\sigma \,\|\, \pi_{\sigma,J} \otimes f_{J^c} \big) \le \frac{1}{2}\, \mathrm{tr}\big( (\mathbf{I}_d - \Pi_J) H_\sigma (\mathbf{I}_d - \Pi_J) \big)
  = \frac{1}{2} \sum_{j \in J^c} \zeta_j.
\]
With~\eqref{eq:certified-identity}, this gives~\eqref{eq:certified-bound}. By the chain rule, and since $f_{J^c}$ is a product density, we also have
\[
  \KL\big( \pi_\sigma \,\|\, \pi_{\sigma,J} \otimes f_{J^c} \big) \ge \KL(\pi_{\sigma,J^c} \,\|\, f_{J^c})
  \ge \sum_{j \in J^c} \KL(\pi_{\sigma,j} \,\|\, f_j),
\]
where $\pi_{\sigma,J^c}$ is the marginal of $\pi_\sigma$ on the coordinates in $J^c$. With $J^c = \{j\}$, this gives the bound $\KL(\pi_{\sigma,j} \,\|\, f_j) \le \zeta_j/2$. Finally, if $\widetilde{q}_j = \lambda_j f_j + (1 - \lambda_j)\, \widehat{g}_j$, the convexity of $\KL$ in its second argument gives
\[
  \Delta_j \le (1 - \lambda_j) \big( \KL(\pi_{\sigma,j} \,\|\, \widehat{g}_j) - \KL(\pi_{\sigma,j} \,\|\, f_j) \big) \le (1 - \lambda_j)\, \KL(\pi_{\sigma,j} \,\|\, \widehat{g}_j),
\]
and if $\lambda_j$ minimises $\KL(\pi_{\sigma,j} \,\|\, \widetilde{q}_j)$, then $\Delta_j \le 0$, since $\Delta_j = 0$ for $\lambda_j = 1$.

For Corollary~\ref{cor:certified}, we combine~\eqref{eq:certified-bound}, the bounds on $\Delta_j$ and Lemma~\ref{lem:target} with Lemma~\ref{lem:criteria}(i). Without~\hypref{H:copula}, we apply Proposition~\ref{prop:certified} to $q_\perp$, and use $\KL(\pi_\sigma \,\|\, q) \le \KL(\pi_\sigma \,\|\, q_\perp) + \log(1/\kappa)$, which follows from $q \ge \kappa\, q_\perp$.

\subsection{Proofs of Proposition~\ref{prop:halfspace} and Corollary~\ref{cor:halfspace}}

Let $\mathbf{Y}$ and $\mathbf{Y}^\star$ be drawn from $f$ and $q^\star$. The vector $(\mathbf{I}_d - \mathbf{v}\mathbf{v}^\top)\mathbf{Y}$ is Gaussian with covariance $\mathbf{I}_d - \mathbf{v}\mathbf{v}^\top$ and independent of $\langle \mathbf{v}, \mathbf{Y} \rangle$. Since $A$ only depends on $\langle \mathbf{v}, \mathbf{Y} \rangle$, the same holds under $q^\star$, with $\langle \mathbf{v}, \mathbf{Y}^\star \rangle$ distributed as $V^\star \sim \mathcal{L}(V \mid V \ge \alpha)$. Hence $Y^\star_j = v_j V^\star + W_j$, where $W_j \sim \mathcal{N}(0, 1 - v_j^2)$ is independent of $V^\star$, and $q^\star_j$ has mean $\mu_j = v_j \mu_\alpha$ and variance $1 - v_j^2 (1 - \sigma_\alpha^2)$.

For the lower bound, let $h$ be a density on $\R$ with mean $\mu$ and variance $s^2$, and let $\varphi_{\mu,s}$ be the Gaussian density with the same mean and variance. Since $\log(\varphi_{\mu,s}/\varphi)$ is a polynomial of degree~$2$, its integrals against $h$ and $\varphi_{\mu,s}$ coincide, so that
\[
  \KL(h \,\|\, \varphi) = \KL(h \,\|\, \varphi_{\mu,s}) + \KL(\varphi_{\mu,s} \,\|\, \varphi) \ge \KL(\varphi_{\mu,s} \,\|\, \varphi)
  = \frac{1}{2} \big( \mu^2 + s^2 - 1 - \log s^2 \big) \ge \frac{\mu^2}{2} .
\]
Applying this bound to $q^\star_j$ and summing over $j$, with $\sum_j \mu_j^2 = \mu_\alpha^2$, gives the lower bound in~\eqref{eq:halfspace-marginals}. For the upper bound, the density $q^\star_j$ is the mixture over $V^\star$ of the densities $\mathcal{N}(v_j V^\star, 1 - v_j^2)$, so that, by convexity,
\[
  \KL(q^\star_j \,\|\, \varphi) \le \frac{1}{2}\, \E\Big[ v_j^2 (V^\star)^2 - v_j^2 - \log(1 - v_j^2) \Big]
  = \frac{v_j^2\, (\mu_\alpha^2 + \sigma_\alpha^2)}{2} + \frac{1}{2} \Big( -v_j^2 - \log(1 - v_j^2) \Big).
\]
Since, for any $y \in [0, 1)$,
\[
  -y - \log(1 - y) = \sum_{k \ge 2} \frac{y^k}{k} \le \frac{y^2}{2(1 - y)},
\]
and since $\sum_j v_j^4 \le v_\infty^2$, summing over $j$ gives the upper bound. The bounds~\eqref{eq:halfspace-tc} then follow from~\eqref{eq:split-p}, and the last claim from~\eqref{eq:split-qperp} with $\kappa = 1$, which gives
\[
  \KL(q^\star \,\|\, q) = \TC(q^\star) + \sum_{j=1}^d \KL(q^\star_j \,\|\, \widetilde{q}_j).
\]
This ends the proof of the proposition.

For Corollary~\ref{cor:halfspace}, we have, as $\alpha \to \infty$ \citep[proof of Lemma~8]{beh2026consistency},
\[
  \log \frac{1}{p} = \frac{\alpha^2}{2} + \log \alpha + \frac{1}{2} \log(2\pi) + o(1), \qquad
  \mu_\alpha^2 = \alpha^2 + 2 + o(1), \qquad \sigma_\alpha^2 = o(1);
\]
plugging these expansions in~\eqref{eq:halfspace-tc}, with $\varepsilon(\mathbf{v}) \to 0$, gives the result.

\section{Heavy-tailed dependent variables in dimension 20}\label{app:student}

The second example is a linear event on $20$ dependent variables $Z_1, \dots, Z_{20}$, with Student marginals with $\nu = 3$ degrees of freedom and a Gaussian copula with equicorrelation $\rho = 0.5$:
\begin{equation}\label{eq:student}
p = \Prob\Big( \frac{1}{\sqrt{20}} \sum_{j=1}^{20} Z_j \ge 44 \Big).
\end{equation}
We write $Z_j = F_\nu^{-1}\big(\Phi(Y_j)\big)$ with $\mathbf{Y} = \mathbf{L}\mathbf{X}$, where $F_\nu$ is the Student cumulative distribution function, $\mathbf{L}$ is the lower Cholesky factor of the correlation matrix, and $\mathbf{X} \sim \mathcal{N}(\mathbf{0}, \mathbf{I}_{20})$. Despite the heavy tails, the event is mostly reached collectively: a single very large variable only contributes about $2.9 \times 10^{-6}$ to $p$, and among the draws of a crude Monte Carlo run that fall in $A$, between $4$ and $11$ variables exceed $10$ (quantiles of order $0.1$ and $0.9$). This requires a large value of $x_1$, which enters all the $Y_j$, so that $q^\star$ is concentrated around a single direction. This example, favourable to parametric mixtures, thus measures the price of the nonparametric family. Since $G$ is decreasing in each $Y_j$, the set $A$ is connected, and $K = 1$ is the adapted number of components.

\begin{table}[tb]
\centering
\caption{Heavy-tailed dependent variables in dimension 20 ($p = 1.0160 \times 10^{-4}$): results over $100$ independent runs; same notation as in Table~\ref{tab:fourbranch}. All the runs stopped. The reference value has itself a coefficient of variation of $0.70\%$ ($95\%$ interval $\pm 1.4\%$), which is not included in the confidence intervals of the bias.}\label{tab:student}
\vspace{4pt}
\footnotesize
\setlength{\tabcolsep}{4pt}
\begin{tabular}{@{}lcccccc@{}}
\toprule
Method & $N_G$ & relative bias & cv & mean $\cvhat$ & coverage & $\VRF$ \\
\midrule
proposed method & $11\,000$ ($11\,000$) & $+1.5\% \pm 1.5\%$ & $7.7\%$ & $6.9\%$ & $96\%$ & $152$ \\
subset simulation & $14\,560$ ($16\,100$) & $-0.4\% \pm 3.3\%$ & $16.7\%$ & $10.1\%$ & $73\%$ & $24$ \\
iCE-GM, $K = 1$ & $12\,060$ ($12\,000$) & $+0.2\% \pm 2.4\%$ & $12.3\%$ & -- & -- & $54$ \\
iCE-vMFNM, $K = 1$ & $12\,000$ ($12\,000$) & $-1.1\% \pm 0.8\%$ & $4.3\%$ & -- & -- & $442$ \\
crude Monte Carlo & $11\,000$ & $0$ & $94.6\%$ & -- & -- & $1$ \\
\bottomrule
\end{tabular}
\end{table}

\begin{figure}[tb]
\centering
\includegraphics[width=\textwidth]{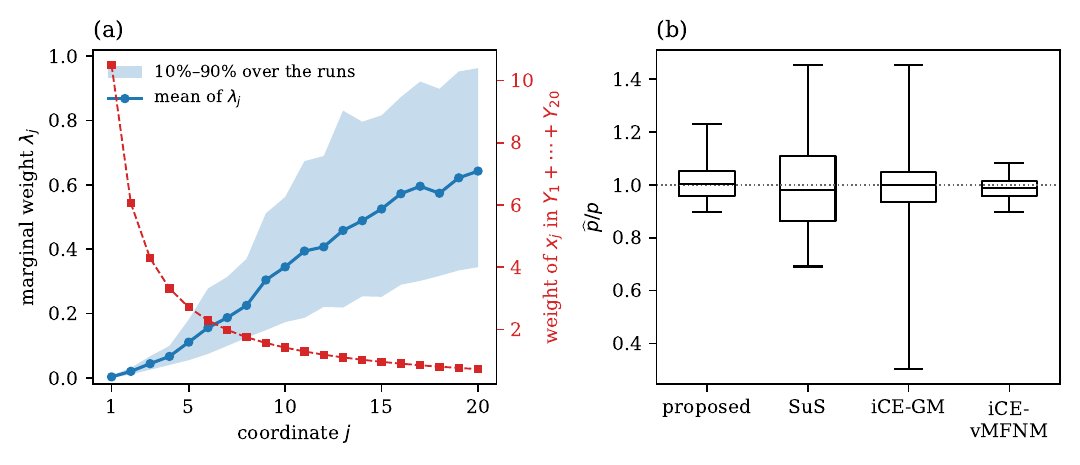}
\caption{Heavy-tailed dependent variables in dimension 20. (a) Estimated marginal weights $\lambda_j$ of the final auxiliary density (mean and $10\%$--$90\%$ band over $100$ runs), and weight of the coordinate $x_j$ in $Y_1 + \dots + Y_{20}$ (red, right axis). (b) Ratios $\widehat{p}/p$ over $100$ independent runs (boxes: quartiles; whiskers: extreme values).}\label{fig:student}
\end{figure}

The proposed method stops after four or five iterations ($N_G = 11\,000$ on average), with a coefficient of variation of $7.7\%$ ($\VRF = 152$), estimates between $0.90$ and $1.23$ times $p$, and a coverage of $96\%$ (Table~\ref{tab:student}). As expected, iCE-vMFNM is the most accurate method, with a variance three times smaller ($\mathrm{cv} = 4.3\%$), and four times smaller per draw from the final auxiliary density ($n\, \mathrm{cv}^2 = 5.5$, against $24$ with the $N + M = 4000$ draws of the proposed method); the proposed method comes next, ahead of iCE-GM ($\mathrm{cv} = 12.3\%$, with one run off by a factor of about $3$) and of subset simulation ($\mathrm{cv} = 16.7\%$, coverage $73\%$). The marginal weights rank the coordinates by influence (Figure~\ref{fig:student}a): $\lambda_1$ is practically zero (at most $0.01$), and $\lambda_j$ increases with $j$, up to $0.64$ on average for $x_{20}$, in the order of the weights of the coordinates $x_j$ in $Y_1 + \dots + Y_{20}$. This ranking reflects the Cholesky factor $\mathbf{L}$, since the variables $Z_j$ are exchangeable. The bandwidth multiplier reaches the upper end $64$ of its range in $62$ runs, and the median copula weight is $\kappa = 0.39$: the auxiliary density is close to a product of its learned marginals.

\section{Duffing oscillator in dimension 100}\label{app:duffing}

The third example is the nonlinear oscillator of \citet{chiron2023failure}, driven by a random load. The displacement $z$ solves
\begin{equation}\label{eq:duffing}
\ddot z(t) + 0.2\pi\, \dot z(t) + 4\pi^2 \big( z(t) + z(t)^3 \big) = -\sqrt{2 S_0\, \Delta\omega} \sum_{i=1}^{50} \big( x_i \cos(\omega_i t) + x_{50+i} \sin(\omega_i t) \big),
\end{equation}
with $z(0) = 0$, $\dot z(0) = 1.5$, and $d = 100$ independent standard normal coordinates. The load is a spectral representation of a white noise of intensity $S_0 = 0.005$, with pulsations $\omega_i = (i - 1)\, \Delta\omega$, $\Delta\omega = 0.3\pi$ rad/s, and the linear part of the oscillator has the natural pulsation $\omega_0 = 2\pi$ rad/s and the damping ratio $5\%$. As in \citet{chiron2023failure}, \eqref{eq:duffing} is integrated by the explicit Euler scheme with a time step of $0.004$~s. Since $\omega_1 = 0$, the coordinate $x_{51}$ has no effect. The event is that the displacement at time $2$~s leaves the interval $(-0.06, 0.1)$,
\begin{equation}\label{eq:duffing_g}
G(\mathbf{x}) = \min\big\{ 0.1 - z(2),\; z(2) + 0.06 \big\},
\end{equation}
so that $A$ has an upper and a lower region, of probabilities $p_{\mathrm{up}} = 3.158 \times 10^{-4}$ and $p_{\mathrm{low}} = 1.162 \times 10^{-4}$. This example tests whether the auxiliary density can represent two modes in dimension $100$; the adapted number of components is $K = 2$.

\begin{table}[tb]
\centering
\caption{Duffing oscillator in dimension 100 ($p = 4.320 \times 10^{-4}$): results over $100$ independent runs; same notation as in Table~\ref{tab:fourbranch}. The reference value has itself a coefficient of variation of $0.48\%$ ($95\%$ interval $\pm 0.9\%$), which is not included in the confidence intervals of the bias.}\label{tab:duffing}
\vspace{4pt}
\footnotesize
\setlength{\tabcolsep}{4pt}
\begin{tabular}{@{}lccccccc@{}}
\toprule
Method & $N_G$ & not stopped & relative bias & cv & mean $\cvhat$ & coverage & $\VRF$ \\
\midrule
proposed method & $40\,100$ ($40\,000$) & $0$ & $+2.0\% \pm 3.3\%$ & $16.6\%$ & $8.6\%$ & $91\%$ & $2.1$ \\
subset simulation & $37\,000$ ($37\,000$) & $0$ & $-0.7\% \pm 1.7\%$ & $8.6\%$ & $5.3\%$ & $78\%$ & $8.5$ \\
iCE-GM, $K = 1$\textsuperscript{a} & $80\,160$ ($20\,000$) & $11$ & $-100\%$ & -- & -- & -- & -- \\
iCE-GM, $K = 2$\textsuperscript{a} & $95\,790$ ($20\,000$) & $15$ & $-100\%$ & -- & -- & -- & -- \\
iCE-vMFNM, $K = 1$ & $490\,350$ ($500\,000$) & $94$ & $-20.0\% \pm 8.3\%$ & $53.2\%$ & -- & -- & --\textsuperscript{b} \\
iCE-vMFNM, $K = 2$ & $441\,850$ ($500\,000$) & $88$ & $-16.2\% \pm 2.6\%$ & $15.8\%$ & -- & -- & --\textsuperscript{b} ($93$) \\
crude Monte Carlo & $40\,000$ & -- & $0$ & $24.1\%$ & -- & -- & $1$ \\
\bottomrule
\end{tabular}

\smallskip
\raggedright\footnotesize \textsuperscript{a}Five runs in each case stopped with a numerical error in the code; the other $95$ estimates are all smaller than $p$ by at least two orders of magnitude, and $N_G$ and the number of runs not stopped are computed on these $95$ runs.\\
\textsuperscript{b}Not reported over all the runs: the estimator is significantly biased. In parentheses, value over the $12$ runs that stopped, after three or four iterations ($15\,000$ to $20\,000$ evaluations), with ratios $\widehat{p}/p$ between $0.92$ and $1.06$.
\end{table}

\begin{figure}[tb]
\centering
\includegraphics[width=\textwidth]{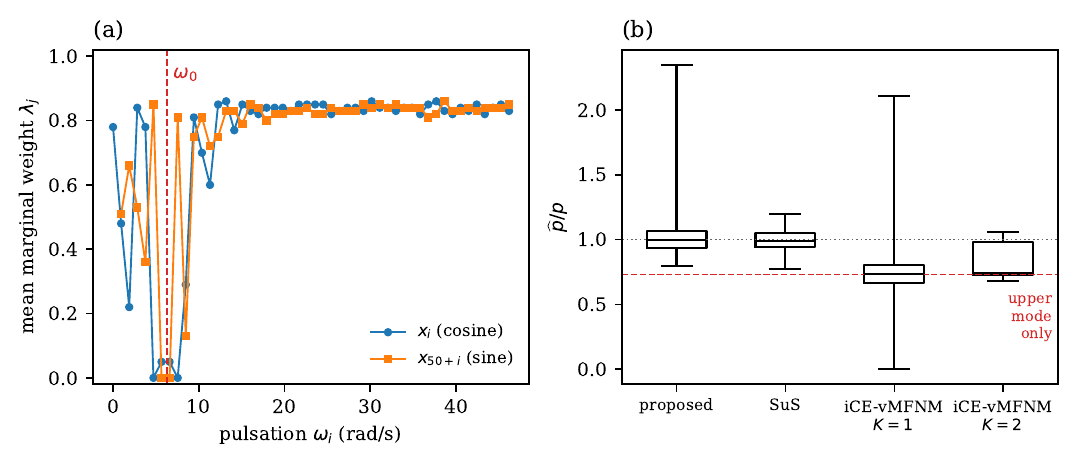}
\caption{Duffing oscillator in dimension 100. (a) Mean over $100$ runs of the estimated marginal weights $\lambda_j$ of the final auxiliary density, against the pulsation $\omega_i$ of the corresponding load term ($x_{51}$, which has no effect, is not shown); dashed line: natural pulsation $\omega_0 = 2\pi$ rad/s. (b) Ratios $\widehat{p}/p$ over $100$ independent runs (boxes: quartiles; whiskers: extreme values); dashed line: $p_{\mathrm{up}}/p$, the value obtained when the lower region of $A$ is missed. iCE-GM is not shown, since all its estimates are close to $0$.}\label{fig:duffing}
\end{figure}

The proposed method stops after six iterations in $98$ runs and seven in the other two ($N_G \approx 40\,000$), without significant bias, and it finds both regions of $A$ in all the runs (Table~\ref{tab:duffing} and Figure~\ref{fig:duffing}b). The median of the ratios $\widehat{p}/p$ is $1.00$, with quartiles $0.93$ and $1.07$, but the coefficient of variation, $16.6\%$, is driven by a few overestimates of the probability of the lower region. The largest one, $2.35$ times $p$, comes with an estimated coefficient of variation of $52\%$, so that the method itself signals it; without this run, the coefficient of variation is $10.5\%$ ($\VRF = 5.3$). The coverage is $91\%$. Subset simulation is the most efficient method in this example ($\mathrm{cv} = 8.6\%$). iCE-GM fails, and iCE-vMFNM misses the lower region in at least half of the runs, even with $K = 2$; with $K = 2$, only $12$ runs stop within $100$ iterations, with ratios between $0.92$ and $1.06$. The marginal weights identify what drives the event (Figure~\ref{fig:duffing}a). On average, $12.8$ coordinates are learned ($\lambda_j < 0.5$), and the nine coordinates learned in at least $97$ runs are, except one, the cosine and sine coordinates of the pulsations between $4.7$ and $8.5$ rad/s, around $\omega_0$: the resonant part of the load. The copula is used almost without defence ($\kappa = 0.046$ on average, median bandwidth multiplier $4.21$).

\end{document}